\ifx\pdfoutput\undefined\else\pdfoutput=1\fi
\documentclass[aps,pra,twocolumn,superscriptaddress,amsmath,amssymb,floatfix,showkeys, nofootinbib]{revtex4-1}

\usepackage{graphicx}
\usepackage{bm}
\usepackage{hyperref}
\usepackage{booktabs}
\usepackage{amsthm}
\usepackage{physics}

\newtheorem{proposition}{Proposition}
\newtheorem{lemma}{Lemma}
\newtheorem{remark}{Remark}

\begin{document}

\title{Noise-Resilient Entanglement Detection via Adaptive-Purity Mutually Unbiased Measurements and Continuous-Variable Quantum Neural Networks}

\author{Mahdi Salehi}
\email{salehi.mahdi@alumni.um.ac.ir}
\affiliation{Department of Physics, Ferdowsi University of Mashhad, Mashhad, Iran}

\date{\today}

\begin{abstract}
Certifying entanglement in high-dimensional quantum systems without full state tomography remains difficult on noisy hardware. Hybrid continuous-variable quantum neural networks (CV-QNNs) can learn nonlinear entanglement classifiers from finite-shot statistics, but prior formulations assume abstract informationally complete (IC) projective readouts and degrade rapidly under photon loss. Here we replace unspecified IC readouts with commuting mutually unbiased measurements (MUMs) of arbitrary purity $\kappa \in (1/d, 1]$, using only $\Delta + 1 \le d + 1$ correlated settings to model isotropic readout unsharpness in the sub-IC regime. We derive tight contraction bounds showing that for states with identical single-mode marginals, outcome distinguishability scales as $(\kappa d - 1)/[4(d-1)]$. Non-local CV-QNN preprocessing bypasses this quadratic suppression by activating a linear $O(\sqrt{\kappa - 1/d})$ marginal channel, improving finite-shot sample complexity near $\kappa \to 1/d^+$. We also co-optimize $\kappa$ under sharpness-cost, log-barrier, and Fock-leakage regularizers across five seeds at $d=3$ ($N_{\mathrm{shots}} = 1000$). Against no-QNN multilayer perceptrons trained on identical MUM statistics, coherent preprocessing reaches $99.88\%$ accuracy versus $50.12\%$ on a sub-IC Kernel Trap, and $72.50\%$ versus $53.05\%$ at $\kappa = 0.38$. Under Kraus photon loss, noise-aware training shifts $\kappa^*$ from $0.636$ to $0.687$ and preserves $99.2\%$ Coherence Trap accuracy at $20\%$ loss per layer.
\end{abstract}

\maketitle

\section{Introduction}
\label{sec:intro}

Entanglement certification plays a central role in quantum communication, precision metrology, and fault-tolerant computation, yet deciding whether a general bipartite mixed state $\rho \in \mathcal{D}(\mathcal{H}_A \otimes \mathcal{H}_B)$ is separable is NP-hard~\cite{Horodecki2009,Gurvits2004}. Standard analytical tools face structural limitations beyond two qubits: the positive partial transpose (PPT) criterion~\cite{Peres1996} misses bound entangled states for $d > 2$, while linear entanglement witnesses $\mathcal{W}$~\cite{Terhal2000} are experimentally accessible but non-universal and require prior structural knowledge of the target state.

To avoid the $O(d^{2M})$ overhead of full state tomography on $M$ modes, two complementary directions have been pursued. Randomized measurements and classical shadows~\cite{Huang2020,Elben2023} estimate nonlinear invariants such as R\'enyi entropies and partial-transpose moments from reduced sample budgets, although statistical variance remains demanding for low-purity bound entangled states in higher dimensions. Alternatively, data-driven methods train classical classifiers on reconstructed density matrices~\cite{Lu2018,Zhang2023} or use variational quantum circuits to process states coherently prior to measurement~\cite{Killoran2019,Bangar2023}.

In bosonic platforms, continuous-variable quantum neural networks (CV-QNNs)~\cite{Killoran2019} combine Gaussian interferometry, squeezing, and displacement with non-Gaussian Kerr interactions. Recently, Rezaei Shokouh and Davoodi Yeganeh~\cite{Yeganeh2026} showed that a hybrid CV-QNN can learn a nonlinear entanglement classifier directly from finite-shot photon-counting statistics, outperforming classical Fock-histogram baselines on phase-encoded Coherence Trap states. Four open issues, however, restrict the physical scope and experimental viability of that approach. First, existing expressivity guarantees invoke an unspecified informationally complete (IC) positive operator-valued measure (POVM), whose local implementation across $M$ modes truncated at dimension $d$ requires $(d+1)^M$ settings; moreover, whenever the readout already exposes the relevant coherences, classical post-processing alone can succeed without coherent quantum preprocessing. Second, prior simulations assume ideal rank-one projective detectors, neglecting both isotropic unsharpness and asymmetric photon-number-resolving (PNR) inefficiency. Third, clean-trained CV-QNN classifiers collapse to random guessing at $5\%$ photon loss per layer~\cite{Yeganeh2026}, and truncated Fock-space models require explicit verification against out-of-subspace leakage and pure dephasing ($T_2^*$). Fourth, testing out-of-distribution (OOD) generalization on PPT bound entangled states requires excluding all PPT states from training while reporting false-positive rates (FPRs) on purity-matched separable controls to rule out purity shortcuts.

In this work, we integrate the commuting, arbitrary-purity mutually unbiased measurement (MUM) formalism of Kalev and Gour~\cite{Kalev2014} and Salehi \textit{et al.}~\cite{Salehi2021,Akhtarshenas2025} into a hybrid CV-QNN classifier operating in the sub-informationally complete (sub-IC) regime with only $\Delta + 1 \le d + 1$ correlated settings. The continuous purity parameter $\kappa \in (1/d, 1]$ provides an analytically tractable model of isotropic readout unsharpness (depolarizing measurement noise), which we complement numerically with asymmetric PNR detector loss and Lindblad pure dephasing. Analytically, we derive tight, saturable contraction bounds on the MUM feature map showing why non-local coherent preprocessing improves finite-shot sample complexity from $\Omega((\kappa - 1/d)^{-2})$ to $O((\kappa - 1/d)^{-1})$ for states with identical single-mode marginals, prove explicitly that a single non-Gaussian Kerr gate rotates maximally entangled states out of the sub-IC null space $\mathcal{K}_\Delta$, and establish expressivity guarantees for arbitrary-purity MUM architectures. Through strictly controlled ablations against classical support vector machines (SVMs) and multilayer perceptrons (MLPs) trained on identical finite-shot MUM histograms ($U(\Theta)=\mathbb{I}$), we isolate the physical regimes in which coherent preprocessing yields a decisive advantage: on a sub-IC Kernel Trap inside $\mathcal{K}_\Delta$, and in the strongly unsharp regime near $\kappa \to 1/d^+$. Promoting $\kappa$ to a trainable parameter regularized by a sharpness cost, an interior-point log-barrier, and an extended-Fock leakage penalty further reveals noise-driven self-adaptation of $\kappa^*$ under Kraus photon loss, while five-seed benchmarks confirm OOD bound-entanglement sensitivity, dimensional scaling ($d=3,4,5$), low Fock-truncation leakage ($d_{\mathrm{sim}}=12$), and tolerance to $T_2^*$ dephasing and asymmetric PNR loss.

The remainder of the paper is organized as follows. Section~\ref{sec:theory} reviews commuting arbitrary-purity MUMs, proves the tight contraction bounds, sample-complexity lemma, kernel-breaking lemma, and MUM expressivity guarantees. Section~\ref{sec:arch} describes the CV-QNN ansatz, regularized objective, adaptive-purity stability, open-system noise models, and variance-reduced SPSA training protocol. Section~\ref{sec:results} presents the multi-seed benchmarks, classical ablations, Kernel Trap results, noise-resilience analyses, open-system audits, and dimensional scaling. Section~\ref{sec:discussion} discusses experimental implementation in circuit QED and trapped-ion platforms, and Sec.~\ref{sec:conclusion} summarizes our conclusions.

\section{Theoretical Framework}
\label{sec:theory}

\subsection{Commuting MUMs with Arbitrary Purity}

Consider a $d$-dimensional Hilbert space $\mathcal{H}_d \cong \mathbb{C}^d$ representing a truncated bosonic mode spanned by the Fock basis $\{\ket{n}\}_{n=0}^{d-1}$. A collection of $\Delta + 1$ POVMs $\{\mathcal{P}^{(b)}\}_{b=0}^{\Delta}$, with $\mathcal{P}^{(b)} = \{P_n^{(b)}\}_{n=0}^{d-1}$, $P_n^{(b)} \ge 0$, and $\sum_{n=0}^{d-1} P_n^{(b)} = \mathbb{I}_d$, forms a set of mutually unbiased measurements of purity $\kappa \in (1/d, 1]$ if~\cite{Kalev2014}
\begin{align}
\mathrm{Tr}\!\left[P_n^{(b)}\right] &= 1, \nonumber \\
\mathrm{Tr}\!\left[P_n^{(b)} P_{n'}^{(b')}\right] &= \frac{1}{d} + \delta_{b,b'}\left(\delta_{n,n'} - \frac{1}{d}\right)\frac{\kappa d - 1}{d - 1}.
\label{eq:mum_def}
\end{align}
The parameter $\kappa = \mathrm{Tr}[(P_n^{(b)})^2]$ quantifies isotropic readout sharpness: $\kappa = 1$ recovers rank-one projective mutually unbiased bases (MUBs), whereas the boundary $\kappa \to 1/d^+$ approaches the trivial maximally mixed POVM $P_n^{(b)} = \mathbb{I}_d / d$.

Following the commuting construction of Salehi \textit{et al.}~\cite{Salehi2021}, when $d$ is a prime power a complete set of $d+1$ MUBs $\{\ket{e_n^{(b)}}\}_{n=0}^{d-1}$ exists, and the isotropic subfamily of commuting MUM elements takes the form
\begin{equation}
P_n^{(b)}(\kappa) = \frac{1}{d}\mathbb{I}_d + s(\kappa)\,\Delta_n^{(b)}, \qquad \Delta_n^{(b)} \equiv \ketbra{e_n^{(b)}}{e_n^{(b)}} - \frac{1}{d}\mathbb{I}_d,
\label{eq:mum_elem}
\end{equation}
where the sharpness factor is
\begin{equation}
s(\kappa) = \sqrt{\frac{\kappa - 1/d}{1 - 1/d}} \in (0, 1].
\label{eq:sharpness}
\end{equation}
Physically, Eq.~\eqref{eq:mum_elem} is equivalent to applying a local isotropic depolarizing noise channel of visibility $s(\kappa)$ immediately prior to an ideal MUB projection. For $d=3$, the four MUB unitaries generating $\ket{e_n^{(b)}} = U^{(b)}\ket{n}$ are $U^{(0)} = \mathbb{I}_3$, the discrete Fourier transform $[U^{(1)}]_{jk} = \omega^{jk}/\sqrt{3}$ with $\omega = e^{2\pi i/3}$, $U^{(2)} = V U^{(1)}$, and $U^{(3)} = V U^{(2)}$, where $V = \mathrm{diag}(1, \omega, \omega)$~\cite{Salehi2021}.

For a two-mode state $\rho \in \mathcal{D}(\mathcal{H}_d \otimes \mathcal{H}_d)$, rather than measuring all $(d+1)^2$ local basis pairs needed for an IC-POVM, we measure only $\Delta + 1 \le d + 1$ correlated settings $\{(b, b)\}_{b=0}^{\Delta}$ with joint POVM elements
\begin{equation}
E_{n_1, n_2}^{(b)}(\kappa) = \overline{P}_{n_1}^{(b)}(\kappa) \otimes P_{n_2}^{(b)}(\kappa),
\label{eq:joint_povm}
\end{equation}
where the overbar denotes complex conjugation in the Fock basis. This mirrors the correlation structure of the fixed analytic MUM entanglement witness~\cite{Chruscinski2018,Li2019,Salehi2021},
\begin{equation}
\mathcal{W}_{\mathrm{MUM}}(\kappa, \Delta) = \frac{d\kappa + \Delta}{d}\,\mathbb{I}_d \otimes \mathbb{I}_d - \sum_{b=0}^{\Delta}\sum_{n=0}^{d-1} \overline{P}_n^{(b)}(\kappa) \otimes P_n^{(b)}(\kappa),
\label{eq:analytic_witness}
\end{equation}
which certifies entanglement whenever $\mathrm{Tr}[\rho\,\mathcal{W}_{\mathrm{MUM}}(\kappa, \Delta)] < 0$.

\subsection{Tight Purity-Dependent Contraction Bounds}

Let $g_{\Theta, \kappa, \Delta}: \mathcal{D}(\mathcal{H}_d^{\otimes 2}) \to \mathbb{R}^{(\Delta+1)d^2}$ denote the quantum-to-classical feature map producing exact outcome probabilities $p_{n_1, n_2}^{(b)}(\rho) = \mathrm{Tr}\!\left[E_{n_1, n_2}^{(b)}(\kappa)\, U(\Theta)\rho U^\dagger(\Theta)\right]$. While generic POVM analyses yield only the Helstrom bound $\frac{1}{2}\|\rho_1 - \rho_2\|_1$~\cite{Yeganeh2026}, the explicit MUM spectrum yields tight, purity-dependent contraction bounds.

\begin{proposition}[Tight Purity-Dependent Contraction of the MUM Feature Map]
\label{prop:contraction}
For any two density operators $\rho_1, \rho_2 \in \mathcal{D}(\mathcal{H}_d^{\otimes 2})$ and any correlated MUM setting $b \in \{0, \dots, \Delta\}$, let $\sigma_i = U(\Theta)\rho_i U^\dagger(\Theta)$. The outcome probabilities satisfy
\begin{align}
\left|p_{n_1, n_2}^{(b)}(\rho_1) - p_{n_1, n_2}^{(b)}(\rho_2)\right| &\le \frac{s(\kappa)}{2}\!\left[\frac{2}{d} + s(\kappa)\!\left(1 - \frac{2}{d}\right)\right]\|\rho_1 - \rho_2\|_1 \nonumber \\
&\le \frac{s(\kappa)}{2}\,\|\rho_1 - \rho_2\|_1,
\label{eq:bound_general}
\end{align}
where $\|\cdot\|_1$ denotes the trace norm. Furthermore, if the pre-measurement states $\sigma_1$ and $\sigma_2$ share identical single-mode reduced marginals ($\mathrm{Tr}_A[\sigma_1 - \sigma_2] = \mathrm{Tr}_B[\sigma_1 - \sigma_2] = 0$), the linear term in $s(\kappa)$ vanishes identically and the bound tightens to

\begin{equation}
\begin{aligned}
&\left|p_{n_1, n_2}^{(b)}(\rho_1) - p_{n_1, n_2}^{(b)}(\rho_2)\right| \\  
& \quad \le \frac{s(\kappa)^2}{4}\,\|\rho_1 - \rho_2\|_1  = \frac{\kappa d - 1}{4(d - 1)}\,\|\rho_1 - \rho_2\|_1.
\end{aligned}
\label{eq:bound_tight}
\end{equation}

Both the first inequality in Eq.~\eqref{eq:bound_general} and the equal-marginal bound in Eq.~\eqref{eq:bound_tight} are tight for every $d \ge 2$ and $\kappa \in (1/d, 1]$.
\end{proposition}

\begin{proof}
Expanding Eq.~\eqref{eq:joint_povm} via Eq.~\eqref{eq:mum_elem} gives
\begin{align}
E_{n_1, n_2}^{(b)}(\kappa) &= \frac{1}{d^2}\mathbb{I}_{d^2} + \frac{s(\kappa)}{d}\!\left(\overline{\Delta}_{n_1}^{(b)} \otimes \mathbb{I}_d + \mathbb{I}_d \otimes \Delta_{n_2}^{(b)}\right) \nonumber \\
&\quad + s(\kappa)^2\,\overline{\Delta}_{n_1}^{(b)} \otimes \Delta_{n_2}^{(b)}.
\label{eq:povm_expand}
\end{align}
Because $\mathrm{Tr}[\sigma_1 - \sigma_2] = 0$, subtracting any scalar multiple $c\,\mathbb{I}_{d^2}$ leaves $\mathrm{Tr}[E_{n_1,n_2}^{(b)}(\kappa)(\sigma_1 - \sigma_2)]$ invariant. The eigenvalues of $P_n^{(b)}(\kappa)$ are $\lambda_{\max} = \frac{1}{d} + s(\kappa)(1 - \frac{1}{d})$ and $\lambda_{\min} = \frac{1}{d}(1 - s(\kappa))$, so the spectrum of $E_{n_1, n_2}^{(b)}(\kappa)$ lies in $[\lambda_{\min}^2, \lambda_{\max}^2]$. Choosing the spectral midpoint $c^* = \frac{1}{2}(\lambda_{\max}^2 + \lambda_{\min}^2)$ minimizes the operator norm of $A \equiv E_{n_1, n_2}^{(b)}(\kappa) - c^*\,\mathbb{I}_{d^2}$:
\begin{equation*}
\|A\|_\infty = \frac{\lambda_{\max}^2 - \lambda_{\min}^2}{2} = \frac{s(\kappa)}{2}\!\left[\frac{2}{d} + s(\kappa)\!\left(1 - \frac{2}{d}\right)\right] \le \frac{s(\kappa)}{2},
\end{equation*}
for all $d \ge 2$ and $s(\kappa) \in (0, 1]$. Applying H\"older's inequality and unitary invariance ($\|\sigma_1 - \sigma_2\|_1 = \|\rho_1 - \rho_2\|_1$) yields Eq.~\eqref{eq:bound_general}. Tightness of the first inequality is saturated by the orthogonal product states $\sigma_1 = \ketbra{\overline{e_{n_1}^{(b)}}, e_{n_2}^{(b)}}{\overline{e_{n_1}^{(b)}}, e_{n_2}^{(b)}}$ and $\sigma_2 = \ketbra{\overline{e_{m_1}^{(b)}}, e_{m_2}^{(b)}}{\overline{e_{m_1}^{(b)}}, e_{m_2}^{(b)}}$ with $m_1 \neq n_1$ and $m_2 \neq n_2$, which lie in the $\lambda_{\max}^2$ and $\lambda_{\min}^2$ eigenspaces of $E_{n_1,n_2}^{(b)}(\kappa)$, respectively: here $\|\sigma_1 - \sigma_2\|_1 = 2$ and $p_{n_1,n_2}^{(b)}(\rho_1) - p_{n_1,n_2}^{(b)}(\rho_2) = \lambda_{\max}^2 - \lambda_{\min}^2 = 2\|A\|_\infty$. (The second inequality in Eq.~\eqref{eq:bound_general} is saturated for $d=2$ at any $\kappa$ and for all $d \ge 2$ at $\kappa=1$, recovering the Helstrom bound.)

When $\sigma_1$ and $\sigma_2$ share identical reduced marginals, $X \equiv \sigma_1 - \sigma_2$ satisfies $\mathrm{Tr}_A[X] = \mathrm{Tr}_B[X] = 0$, so both single-mode terms in Eq.~\eqref{eq:povm_expand} and the identity shifts in $\overline{\Delta}_{n_1}^{(b)} \otimes \Delta_{n_2}^{(b)}$ vanish under the trace, yielding
\begin{equation*}
p_{n_1,n_2}^{(b)}(\rho_1) - p_{n_1,n_2}^{(b)}(\rho_2) = s(\kappa)^2\,x_{n_1,n_2},
\end{equation*}
where $x_{i,j} \equiv \bra{\overline{e_i^{(b)}}, e_j^{(b)}} X \ket{\overline{e_i^{(b)}}, e_j^{(b)}}$. Pinching $X$ in the orthonormal product basis $\{\ket{\overline{e_i^{(b)}}, e_j^{(b)}}\}$ cannot increase the trace norm, hence $\sum_{i,j} |x_{i,j}| \le \|X\|_1$. Moreover, $\mathrm{Tr}_A[X] = \mathrm{Tr}_B[X] = 0$ enforces vanishing row and column sums $\sum_j x_{i,j} = \sum_i x_{i,j} = 0$, which imply
\begin{align*}
\sum_{j \neq n_2} |x_{n_1,j}| &\ge |x_{n_1,n_2}|, \qquad \sum_{i \neq n_1} |x_{i,n_2}| \ge |x_{n_1,n_2}|, \\
\sum_{i \neq n_1,\, j \neq n_2} |x_{i,j}| &\ge \left|\sum_{i \neq n_1,\, j \neq n_2} x_{i,j}\right| = \left|-\sum_{i \neq n_1} x_{i,n_2}\right| = |x_{n_1,n_2}|.
\end{align*}
Summing these four disjoint index blocks gives $4|x_{n_1,n_2}| \le \sum_{i,j}|x_{i,j}| \le \|X\|_1 = \|\rho_1 - \rho_2\|_1$, and substituting $s(\kappa)^2 = (\kappa d - 1)/(d - 1)$ establishes Eq.~\eqref{eq:bound_tight}. Equality is saturated for any $m_1 \neq n_1$, $m_2 \neq n_2$ by the orthogonal maximally entangled states
\begin{align*}
\ket{\psi_1} &= \frac{1}{\sqrt{2}}\!\left(\ket{\overline{e_{n_1}^{(b)}}, e_{n_2}^{(b)}} + \ket{\overline{e_{m_1}^{(b)}}, e_{m_2}^{(b)}}\right), \\
\ket{\psi_2} &= \frac{1}{\sqrt{2}}\!\left(\ket{\overline{e_{n_1}^{(b)}}, e_{m_2}^{(b)}} + \ket{\overline{e_{m_1}^{(b)}}, e_{n_2}^{(b)}}\right),
\end{align*}
which share identical reduced marginals $\mathrm{Tr}_B[\sigma_i] = \frac{1}{2}(\ketbra{\overline{e_{n_1}^{(b)}}}{\overline{e_{n_1}^{(b)}}} + \ketbra{\overline{e_{m_1}^{(b)}}}{\overline{e_{m_1}^{(b)}}})$ and $\mathrm{Tr}_A[\sigma_i] = \frac{1}{2}(\ketbra{e_{n_2}^{(b)}}{e_{n_2}^{(b)}} + \ketbra{e_{m_2}^{(b)}}{e_{m_2}^{(b)}})$, satisfy $\|\sigma_1 - \sigma_2\|_1 = 2$, and achieve $|p_{n_1,n_2}^{(b)}(\rho_1) - p_{n_1,n_2}^{(b)}(\rho_2)| = \frac{1}{2}s(\kappa)^2 = \frac{\kappa d - 1}{4(d-1)}\|\rho_1 - \rho_2\|_1$.
\end{proof}

Proposition~\ref{prop:contraction} directly governs the finite-shot sample complexity of distinguishing states near the maximally mixed boundary $\kappa \to 1/d^+$.

\begin{lemma}[Finite-Shot Sample Complexity Near the Unsharp Boundary]
\label{lem:sample}
Consider distinguishing two states $\rho_1, \rho_2 \in \mathcal{D}(\mathcal{H}_d^{\otimes 2})$ with error probability at most $\epsilon \in (0, 1/2)$ using $N_{\mathrm{shots}}$ independent shots in each of the $\Delta + 1$ correlated MUM settings of purity $\kappa \in (1/d, 1)$. Let $\sigma_i = U(\Theta)\rho_i U^\dagger(\Theta)$.
\begin{enumerate}
    \item If $\sigma_1$ and $\sigma_2$ share identical single-mode marginals (for example, under $U(\Theta) = \mathbb{I}$ or any local unitary $U_A \otimes U_B$ acting on equal-marginal pairs such as Coherence Trap states), any decision rule requires
    \begin{equation}
    N_{\mathrm{shots}} \ge \frac{8(1 - 2\epsilon)^2 [1 - s(\kappa)]^2}{(\Delta + 1)\,d^2\,\|\rho_1 - \rho_2\|_1^2}\,s(\kappa)^{-4} = \Omega\!\left((\kappa - 1/d)^{-2}\right).
    \label{eq:sample_lower_eq}
    \end{equation}
    \item Conversely, if a non-local circuit $U(\Theta)$ induces a nonzero single-mode marginal separation $\Delta_{\mathrm{marg}} \equiv \left|\mathrm{Tr}\!\left[\overline{\Delta}_{n_1}^{(b)}\,\mathrm{Tr}_B(\sigma_1 - \sigma_2)\right]\right| > 0$ in some setting $b$, then a threshold test on the empirical marginal $\hat{p}_A^{(b)}(n_1) = \sum_{n_2}\hat{p}_{n_1,n_2}^{(b)}$ achieves error probability at most $\epsilon$ with
    \begin{equation}
    N_{\mathrm{shots}} \le \frac{2\ln(2/\epsilon)}{\Delta_{\mathrm{marg}}^2}\,s(\kappa)^{-2} = O\!\left((\kappa - 1/d)^{-1}\right),
    \label{eq:sample_upper_gen}
    \end{equation}
    which matches the minimax lower bound $\Omega((\kappa - 1/d)^{-1})$ for arbitrary states.
\end{enumerate}
\end{lemma}

\begin{proof}
Let $P_{\mathrm{joint}} = \bigotimes_{b=0}^{\Delta} [p^{(b)}(\rho_1)]^{\otimes N_{\mathrm{shots}}}$ and $Q_{\mathrm{joint}} = \bigotimes_{b=0}^{\Delta} [p^{(b)}(\rho_2)]^{\otimes N_{\mathrm{shots}}}$ denote the joint $N_{\mathrm{shots}}$-sample distributions across the $\Delta + 1$ independent settings. By Le Cam's two-point bound, Pinsker's inequality~\cite{Tsybakov2009}, and additivity of the Kullback--Leibler (KL) divergence, any classifier with error probability at most $\epsilon$ satisfies
\begin{equation*}
\begin{aligned}
&1 - 2\epsilon \le d_{\mathrm{TV}}(P_{\mathrm{joint}}, Q_{\mathrm{joint}})  \\ 
& \quad \qquad \quad \quad \le \sqrt{\frac{N_{\mathrm{shots}}}{2}\sum_{b=0}^{\Delta} D_{\mathrm{KL}}\!\left(p^{(b)}(\rho_1)\,\|\,p^{(b)}(\rho_2)\right)}.
\end{aligned}
\end{equation*}
Using $D_{\mathrm{KL}}(p\|q) \le \chi^2(p\|q) = \sum_x (p_x - q_x)^2/q_x$ together with the uniform lower bound $p_{n_1,n_2}^{(b)}(\rho_2) \ge \lambda_{\min}^2 = [1 - s(\kappa)]^2 / d^2$ for $\kappa < 1$, we obtain
\begin{equation*}
D_{\mathrm{KL}}\!\left(p^{(b)}(\rho_1)\,\|\,p^{(b)}(\rho_2)\right) \le \frac{d^2}{[1 - s(\kappa)]^2}\,\left\|p^{(b)}(\rho_1) - p^{(b)}(\rho_2)\right\|_2^2.
\end{equation*}
Under equal single-mode marginals, the proof of Proposition~\ref{prop:contraction} gives $\sum_{n_1,n_2}|p_{n_1,n_2}^{(b)}(\rho_1) - p_{n_1,n_2}^{(b)}(\rho_2)| \le s(\kappa)^2\|\rho_1 - \rho_2\|_1$ and $\max_{n_1,n_2}|p_{n_1,n_2}^{(b)}(\rho_1) - p_{n_1,n_2}^{(b)}(\rho_2)| \le \frac{1}{4}s(\kappa)^2\|\rho_1 - \rho_2\|_1$, so $\|p^{(b)}(\rho_1) - p^{(b)}(\rho_2)\|_2^2 \le \frac{1}{4}s(\kappa)^4\|\rho_1 - \rho_2\|_1^2$. Substituting into the Le Cam--Pinsker inequality and recalling $s(\kappa)^2 = (\kappa - 1/d)/(1 - 1/d)$ yields Eq.~\eqref{eq:sample_lower_eq}. (For general states, $\|p^{(b)}(\rho_1) - p^{(b)}(\rho_2)\|_2^2 \le \frac{1}{2}s(\kappa)^2\|\rho_1 - \rho_2\|_1^2$, giving the matching general lower bound $\Omega((\kappa - 1/d)^{-1})$.)

For Eq.~\eqref{eq:sample_upper_gen}, summing Eq.~\eqref{eq:povm_expand} over $n_2$ eliminates the $s(\kappa)^2$ term identically and yields the exact linear single-mode marginal $p_A^{(b)}(n_1; \rho_i) = \frac{1}{d} + s(\kappa)\,\mathrm{Tr}[\overline{\Delta}_{n_1}^{(b)}\,\mathrm{Tr}_B(\sigma_i)]$. Thus $|p_A^{(b)}(n_1; \rho_1) - p_A^{(b)}(n_1; \rho_2)| = s(\kappa)\Delta_{\mathrm{marg}}$. By Hoeffding's inequality~\cite{Hoeffding1963} applied to the empirical mean $\hat{p}_A^{(b)}(n_1)$ of $N_{\mathrm{shots}}$ Bernoulli indicators, the midpoint threshold test misclassifies either state with probability at most $\exp\!\left(-\frac{1}{2}N_{\mathrm{shots}} s(\kappa)^2 \Delta_{\mathrm{marg}}^2\right)$, which is bounded by $\epsilon$ whenever Eq.~\eqref{eq:sample_upper_gen} holds.
\end{proof}

\subsection{The Sub-IC Null Space $\mathcal{K}_\Delta$ and Necessity of Coherent Preprocessing}

Whenever a readout POVM is informationally complete, the map $g_{\mathbb{I}, \kappa}$ is already injective for the trivial identity circuit $U(\Theta) = \mathbb{I}$, so classical neural networks can approximate arbitrary nonlinear functions of $\rho$ without a quantum circuit. In our sub-IC protocol, however, $\Delta + 1 \le d + 1$ correlated MUM settings span at most $(\Delta + 1)(d^2 - 1)$ linearly independent traceless observables, strictly fewer than the $d^4 - 1$ real parameters of a two-mode state $\rho \in \mathcal{D}(\mathcal{H}_d^{\otimes 2})$ (for $d=3$, at most $32 < 80$, and only $24/80 = 30.0\%$ for three settings).

Consequently, the fixed sub-IC readout possesses a nontrivial Hermitian kernel (null space),
\begin{equation}
\mathcal{K}_{\Delta} = \left\{X = X^\dagger : \mathrm{Tr}\!\left[E_{n_1,n_2}^{(b)}(\kappa)\,X\right] = 0\;\;\forall\, b \le \Delta,\; n_1, n_2\right\}.
\label{eq:kernel}
\end{equation}
Any two states whose difference $\rho_1 - \rho_2$ lies in $\mathcal{K}_{\Delta}$ produce strictly identical probability vectors in all measured MUM settings, rendering \textit{every} classical post-processing model (linear witness, SVM, or deep MLP) fundamentally blind (bounded at $50\%$ random guessing) even at $\kappa = 1$. Introducing a trainable non-Gaussian circuit $U(\Theta)$ rotates the effective measurement subspace to $U^\dagger(\Theta) E_{n_1,n_2}^{(b)}(\kappa) U(\Theta)$, mapping correlations out of $\mathcal{K}_\Delta$ into the measured correlated MUM histograms using only $O(d)$ settings.

\begin{lemma}[Nontriviality of $\mathcal{K}_\Delta$ and Kernel Breaking by a Single Kerr Gate]
\label{lem:kerr}
For $d=3$, the sub-IC null space $\mathcal{K}_3$ of all four correlated MUMs contains the traceless part of maximally entangled states; specifically, for $\ket{\psi_{\mathcal{K}}} = (\mathbb{I}_3 \otimes U^{(1)})\ket{\Phi^+}$ with $\ket{\Phi^+} = \frac{1}{\sqrt{3}}\sum_{n=0}^{2}\ket{n,n}$, the density operator $\rho_{\mathcal{K}} = \ketbra{\psi_{\mathcal{K}}}{\psi_{\mathcal{K}}}$ satisfies $\rho_{\mathcal{K}} - \frac{1}{9}\mathbb{I}_9 \in \mathcal{K}_3$ for every $\kappa \in (1/3, 1]$. Moreover, applying the single non-Gaussian Kerr gate $K_1(2\pi/3) \otimes \mathbb{I}_3$ from the CV-QNN ansatz [Eq.~\eqref{eq:gates}] maps $\rho_{\mathcal{K}} - \frac{1}{9}\mathbb{I}_9$ strictly outside $\mathcal{K}_2 \supset \mathcal{K}_3$, producing peak probabilities $\kappa/3$ (contrast $(3\kappa - 1)/9 > 0$ from uniformity) in correlated setting $b=2$.
\end{lemma}

\begin{proof}
For any two-mode pure state $(\mathbb{I}_3 \otimes M)\ket{\Phi^+}$ and correlated MUB outcome $(n_1, n_2)$ in setting $b \in \{0,1,2,3\}$, direct expansion using $\ket{e_n^{(b)}} = U^{(b)}\ket{n}$ gives the amplitude
\begin{equation*}
\bra{\overline{e_{n_1}^{(b)}}, e_{n_2}^{(b)}} (\mathbb{I}_3 \otimes M)\ket{\Phi^+} = \frac{1}{\sqrt{3}}\!\left[(U^{(b)})^\dagger M U^{(b)}\right]_{n_2, n_1}.
\end{equation*}
For $M = U^{(1)}$ (the discrete Fourier transform $F_3$), direct evaluation across the four MUB unitaries $U^{(0)} = \mathbb{I}_3$, $U^{(1)} = F_3$, $U^{(2)} = V F_3$, and $U^{(3)} = V^2 F_3$ (with $V = \mathrm{diag}(1,\omega,\omega)$) shows that every entry of $(U^{(b)})^\dagger F_3 U^{(b)}$ has modulus $1/\sqrt{3}$, hence $p_{n_1,n_2}^{(b)}(\rho_{\mathcal{K}}; 1) = 1/9$ for all $b \in \{0,1,2,3\}$ and $n_1, n_2 \in \{0,1,2\}$. Because Eq.~\eqref{eq:povm_expand} preserves uniformity, $p_{n_1,n_2}^{(b)}(\rho_{\mathcal{K}}; \kappa) = 1/9$ for all $\kappa \in (1/3, 1]$, proving $\rho_{\mathcal{K}} - \frac{1}{9}\mathbb{I}_9 \in \mathcal{K}_3$.

Now consider the Kerr gate $K_1(\chi) = e^{i\chi \hat{n}_1^2}$ on mode $1$ at $\chi = 2\pi/3$. Since $n^2 \equiv (0, 1, 1) \pmod{3}$ for $n \in \{0,1,2\}$, we have the exact operator identity $K_1(2\pi/3) = \mathrm{diag}(1, \omega, \omega) = V$. Using the transpose identity $(V \otimes \mathbb{I}_3)\ket{\Phi^+} = (\mathbb{I}_3 \otimes V)\ket{\Phi^+}$, the rotated state is $\ket{\psi_{\mathcal{K}}'} = (\mathbb{I}_3 \otimes F_3 V)\ket{\Phi^+}$. In setting $b=2$ ($U^{(2)} = V F_3$), direct matrix multiplication yields $|[(U^{(2)})^\dagger (F_3 V) U^{(2)}]_{n_2, n_1}|^2 = \delta_{n_2, \pi(n_1)}$ with the permutation $\pi(0)=0, \pi(1)=2, \pi(2)=1$, giving sharp probabilities $1/3$ on the three matched outcomes and $0$ on the remaining six. Since $\ket{\psi_{\mathcal{K}}'}$ remains maximally entangled (marginals $\mathbb{I}_3/3$), Eq.~\eqref{eq:fast_kappa} yields $p_{n_1, \pi(n_1)}^{(2)}(\kappa) = \frac{1}{9} + \frac{2}{9}s(\kappa)^2 = \kappa/3$ and $p_{n_1, n_2 \neq \pi(n_1)}^{(2)}(\kappa) = (1-\kappa)/6$, exiting $\mathcal{K}_2$ with exact contrast $\kappa/3 - 1/9 = (3\kappa - 1)/9 > 0$ for every $\kappa \in (1/3, 1]$.
\end{proof}

\subsection{Expressivity of Arbitrary-Purity MUM Readouts}

To connect our unsharp MUM architecture with universal approximation guarantees previously stated for abstract IC-POVMs~\cite{Yeganeh2026}, we observe that finite unsharpness $\kappa \in (1/d, 1]$ preserves the full operator span of the underlying MUB projectors.

\begin{proposition}[Expressivity with Arbitrary-Purity MUMs]
\label{prop:expressivity}
Fix any dimension $d$ admitting $d+1$ MUBs and any purity $\kappa \in (1/d, 1]$.
\begin{enumerate}
    \item \textit{Full product MUM readout:} The $(d+1)^2$-setting product MUM POVM $\{\overline{P}_{n_1}^{(b_1)}(\kappa) \otimes P_{n_2}^{(b_2)}(\kappa)\}_{b_1,b_2=0}^{d}$ is informationally complete on $\mathcal{D}(\mathcal{H}_d^{\otimes 2})$ for every $\kappa \in (1/d, 1]$. Consequently, for any continuous entanglement functional $F: \mathcal{D}(\mathcal{H}_d^{\otimes 2}) \to \mathbb{R}$ and any $\varepsilon > 0$, there exists a finite-width classical MLP head $f_\Phi$ (even with $U(\Theta) = \mathbb{I}$) such that $\sup_{\rho}|f_\Phi(\mathbf{x}(\rho)) - F(\rho)| < \varepsilon$.
    \item \textit{Sub-IC correlated MUM readout with CV-QNN:} In the correlated sub-IC regime ($\Delta + 1 \le d + 1$ settings), for any linear entanglement witness $\mathcal{W} = \mathcal{W}^\dagger$ on $\mathcal{H}_d^{\otimes 2}$---and more generally any continuous function $F(\rho)$ depending only on observables in a rotated $(\Delta+1)(d^2-1)$-dimensional correlated MUB subspace $\mathcal{V}_\Delta(\Theta)$---and any $\varepsilon > 0$, there exist a sufficiently deep CV-QNN circuit $U(\Theta)$ built from the universal Gaussian-plus-Kerr gate set~\eqref{eq:gates} and an MLP head $f_\Phi$ such that $\sup_{\rho}|W_{\Theta,\Phi}(\rho) - F(\rho)| < \varepsilon$ for every $\kappa \in (1/d, 1]$.
\end{enumerate}
\end{proposition}

\begin{proof}
From Eq.~\eqref{eq:fast_kappa}, for any fixed setting $(b_1, b_2)$ the unsharp probability vector is related to the ideal MUB probability vector by $\mathbf{p}^{(b_1,b_2)}(\kappa) = (S_\kappa \otimes S_\kappa)\,\mathbf{p}^{(b_1,b_2)}(1)$, where $S_\kappa = s(\kappa)\mathbb{I}_d + \frac{1-s(\kappa)}{d}\mathbf{1}\mathbf{1}^T$. For every $\kappa \in (1/d, 1]$, $s(\kappa) > 0$, so $S_\kappa$ is strictly invertible with explicit inverse
\begin{equation*}
S_\kappa^{-1} = \frac{1}{s(\kappa)}\mathbb{I}_d + \left(1 - \frac{1}{s(\kappa)}\right)\frac{1}{d}\mathbf{1}\mathbf{1}^T.
\end{equation*}
Hence $\{P_n^{(b)}(\kappa)\}$ spans the exact same Hermitian operator subspace as $\{\ketbra{e_n^{(b)}}{e_n^{(b)}}\}$ for all $\kappa > 1/d$. Because a complete set of $d+1$ MUBs spans $\mathrm{Herm}(\mathcal{H}_d)$~\cite{Salehi2021}, the tensor-product set $\{\overline{P}_{n_1}^{(b_1)}(\kappa) \otimes P_{n_2}^{(b_2)}(\kappa)\}_{b_1,b_2=0}^{d}$ spans $\mathrm{Herm}(\mathcal{H}_d^{\otimes 2})$, making the feature map $\rho \mapsto \mathbf{x}(\rho)$ an injective affine homeomorphism onto a compact domain. Part~1 then follows immediately from the universal approximation theorem for ReLU MLPs~\cite{Leshno1993}.

For Part~2, any Hermitian witness $\mathcal{W}$ admits a spectral decomposition $\mathcal{W} = U_{\mathcal{W}}^\dagger (\sum_{n_1,n_2} w_{n_1,n_2} \ketbra{n_1,n_2}{n_1,n_2}) U_{\mathcal{W}}$ with $U_{\mathcal{W}} \in \mathrm{SU}(d^2)$. By universality of the Gaussian-plus-Kerr bosonic gate set on truncated Fock spaces~\cite{Lloyd1999,Killoran2019}, a sufficiently deep circuit $U(\Theta)$ approximates $U_{\mathcal{W}}$ to arbitrary precision in operator norm, while the invertible linear deconvolution $(S_\kappa^{-1} \otimes S_\kappa^{-1})$ on the correlated MUM outcomes is absorbed into the first affine layer of $f_\Phi$, yielding uniform approximation of $\mathrm{Tr}[\rho\mathcal{W}]$ (and, by MLP universality, of any continuous functional supported on $\mathcal{V}_\Delta(\Theta)$) to within $\varepsilon$.
\end{proof}

\section{Hybrid Architecture, Noise Model, and Optimization}
\label{sec:arch}

\subsection{CV-QNN Ansatz and Correlated Finite-Shot MUM Readout}

\begin{figure*}[t]
\centering
\includegraphics[width=0.98\textwidth]{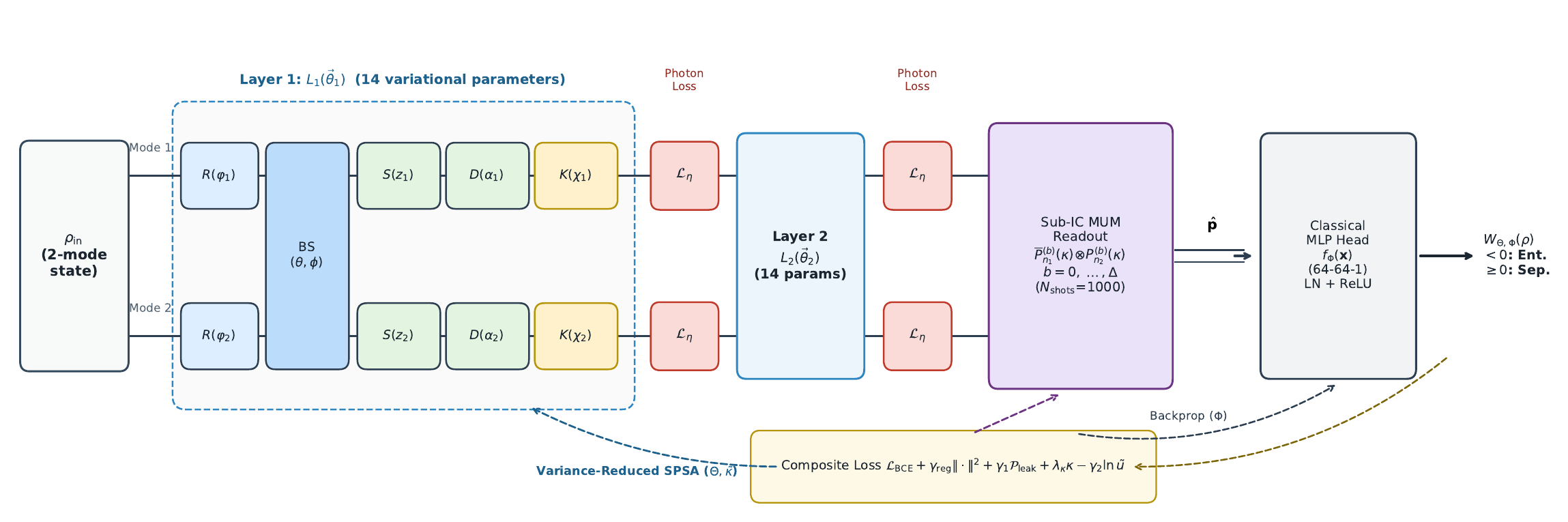}
\caption{Schematic of the hybrid CV-QNN+MUM architecture. A two-mode input state $\rho_{\mathrm{in}}$ traverses $L=2$ variational layers A two-mode input state $\rho_{\mathrm{in}}$ on truncated Fock dimension $d$ traverses $L=2$ variational layers ($14$ real parameters each: $2$ phase rotations, $2$ beamsplitter angles, $4$ complex squeezing, $4$ complex displacement, and $2$ Kerr parameters): single-mode phase rotations $R(\varphi_j)$, a beamsplitter $\mathrm{BS}(\theta,\phi)$, complex squeezers $S(z_j)$, complex displacements $D(\alpha_j)$, and Kerr gates $K(\chi_j)$. Under noisy operation, Kraus photon-loss channels $\mathcal{L}_\eta$ act on each mode after every layer. The output state is measured in $\Delta+1$ correlated sub-IC MUM settings of purity $\kappa$ with $N_{\mathrm{shots}}=1000$ shots per setting, and the centered histogram feeds a classical MLP head $f_\Phi$ producing the witness-like score $W_{\Theta,\Phi}(\rho)$. Quantum and purity parameters $(\Theta,\tilde{\kappa})$ are trained via variance-reduced SPSA with common random numbers under the regularized objective of Eq.~\eqref{eq:loss}, while classical weights $\Phi$ are updated via backpropagation.}
\label{fig:arch}
\end{figure*}

As illustrated in Fig.~\ref{fig:arch}, we employ an $L=2$ layer two-mode bosonic ansatz acting on $\mathcal{H}_d \otimes \mathcal{H}_d$ ($D = d^2$).
Each layer $L_\ell(\bm{\theta}_\ell)$ applies a passive interferometer, complex single-mode squeezing, complex displacement, and non-Gaussian Kerr gates:
\begin{equation}
L_\ell(\bm{\theta}_\ell) = K(\bm{\chi}_\ell) \circ D(\bm{\alpha}_\ell) \circ S(\bm{z}_\ell) \circ U_I(\bm{\varphi}_\ell, \theta_\ell, \phi_\ell),
\label{eq:layer}
\end{equation}
where $U_I = \mathrm{BS}(\theta_\ell, \phi_\ell)\,[R_1(\varphi_{\ell,1}) \otimes R_2(\varphi_{\ell,2})]$ and the constituent bosonic generators on mode $j \in \{1, 2\}$ (with annihilation operator $\hat{a}_j$ and number operator $\hat{n}_j = \hat{a}_j^\dagger \hat{a}_j$) are
\begin{align}
R_j(\varphi) &= e^{-i\varphi \hat{n}_j}, \quad
\mathrm{BS}(\theta,\phi) = e^{-i\theta(e^{i\phi}\hat{a}_1^\dagger \hat{a}_2 + e^{-i\phi}\hat{a}_1 \hat{a}_2^\dagger)}, \nonumber \\
S_j(z) &= e^{\frac{1}{2}(z^*\hat{a}_j^2 - z\hat{a}_j^{\dagger 2})}, \quad
D_j(\alpha) = e^{\alpha\hat{a}_j^\dagger - \alpha^*\hat{a}_j}, \quad
K_j(\chi) = e^{i\chi \hat{n}_j^2},
\label{eq:gates}
\end{align}
with $z_j = r_j e^{i\phi_{s,j}}$ and $\alpha_j = \mathrm{Re}(\alpha_j) + i\,\mathrm{Im}(\alpha_j)$, totaling $14$ real parameters per layer ($28$ for $L=2$). Because matrix exponentiation on truncated $d \times d$ operators preserves exact unitarity within $\mathcal{H}_d$ while suppressing transitions to $n \ge d$, we explicitly penalize and audit out-of-subspace leakage in an extended Fock space (Secs.~\ref{sec:loss} and~\ref{sec:audits}).

After applying $U(\Theta) = L_2(\bm{\theta}_2) L_1(\bm{\theta}_1)$, the output state $\rho_{\mathrm{out}} = U(\Theta)\rho_{\mathrm{in}} U^\dagger(\Theta)$ is measured in the $\Delta + 1$ correlated MUM settings of Eq.~\eqref{eq:joint_povm}. Finite-shot histograms $\hat{\mathbf{p}}^{(b)} \in \mathbb{R}^{d^2}$ are drawn via multinomial sampling with $N_{\mathrm{shots}} = 1000$ per setting during both training and testing. The concatenated vector $\hat{\mathbf{p}} \in \mathbb{R}^{(\Delta+1)d^2}$ is rescaled as $\mathbf{x} = d^2(\hat{\mathbf{p}} - d^{-2}\mathbf{1})$ and processed by a classical multilayer perceptron (MLP) $f_\Phi$ with two hidden layers of $64$ neurons, Layer Normalization, rectified linear unit (ReLU) activations, and $0.1$ dropout. Its scalar output $W_{\Theta,\Phi}(\rho) = f_\Phi(\mathbf{x})$ acts as a data-driven nonlinear witness-like score, classifying $\rho$ as entangled when $W_{\Theta,\Phi}(\rho) < 0$ and separable otherwise. We emphasize that $W_{\Theta,\Phi}(\rho)$ is an empirically learned heuristic functional rather than an analytically certified witness guaranteeing non-negativity over the entire separable set.

\subsection{Adaptive Measurement Purity and Regularized Objective}
\label{sec:loss}

To investigate the accuracy--sharpness trade-off, we also consider an adaptive-purity model where $\kappa$ is co-optimized with $\Theta$. Using Eq.~\eqref{eq:povm_expand}, the unsharp joint probabilities $p_{n_1, n_2}^{(b)}(\kappa)$ follow analytically from the ideal MUB probabilities $p_{n_1, n_2}^{(b)}(1)$ and single-mode marginals $p_A^{(b)}(n_1)$, $p_B^{(b)}(n_2)$:
\begin{align}
p_{n_1, n_2}^{(b)}(\kappa) &= s(\kappa)^2 p_{n_1, n_2}^{(b)}(1) \nonumber \\
&\quad + \frac{s(\kappa)[1 - s(\kappa)]}{d}\!\left(p_A^{(b)}(n_1) + p_B^{(b)}(n_2)\right) \nonumber \\
&\quad + \frac{[1 - s(\kappa)]^2}{d^2}.
\label{eq:fast_kappa}
\end{align}
We parameterize $\kappa$ via an unconstrained logit $\tilde{\kappa} \in [-6, 6]$ (clipped numerically for gradient stability) through the scaled sigmoid
\begin{equation}
\kappa(\tilde{\kappa}) = \frac{1}{d} + \left(1 - \frac{1}{d}\right)\tilde{u}(\tilde{\kappa}), \qquad \tilde{u}(\tilde{\kappa}) = \frac{1}{1 + e^{-\tilde{\kappa}}},
\label{eq:sigmoid_kappa}
\end{equation}
which strictly enforces $\kappa \in (1/d, 1)$.

The composite training objective is
\begin{equation}
\begin{aligned}
\mathcal{L}(\Theta, \tilde{\kappa}, \Phi) &= \mathcal{L}_{\mathrm{BCE}}\!\left(-W_{\Theta,\Phi}(\rho),\, y\right) \\
&\quad + \gamma_{\mathrm{reg}}\sum_{\ell=1}^{L}\sum_{j=1}^{2}\!\left(r_{\ell,j}^2 + |\alpha_{\ell,j}|^2\right) \\
&\quad + \gamma_1\,\mathcal{P}_{\mathrm{leak}}(\Theta)
+ \lambda_\kappa \kappa(\tilde{\kappa})
- \gamma_2 \ln\tilde{u}(\tilde{\kappa}),
\label{eq:loss}
\end{aligned}
\end{equation}
where $\mathcal{L}_{\mathrm{BCE}}$ is binary cross-entropy with logits $-W_{\Theta,\Phi}(\rho)$ ($y=1$ for entangled states), and $\gamma_{\mathrm{reg}} = 10^{-3}$. Two physical regularizers stabilize training:
\begin{enumerate}
    \item \textit{Extended-Fock leakage penalty ($\gamma_1 = 5\times 10^{-2}$):} To ensure physical validity of the truncated bosonic simulation, we construct the single-mode non-number-conserving operators $D^{(d_{\mathrm{ext}})}(\alpha_{\ell,j}) S^{(d_{\mathrm{ext}})}(z_{\ell,j})$ in an enlarged Fock space $d_{\mathrm{ext}} = d + 6$, extract the $d\times d$ submatrix $V_{\ell,j}$, and penalize the mean trace loss into $n \ge d$:
    \begin{equation}
    \mathcal{P}_{\mathrm{leak}}(\Theta) = \frac{1}{2L}\sum_{\ell=1}^{L}\sum_{j=1}^{2}\!\left(1 - \frac{1}{d}\mathrm{Tr}\!\left[V_{\ell,j}^\dagger V_{\ell,j}\right]\right) \in [0, 1].
    \label{eq:leak_pen}
    \end{equation}
    \item \textit{Sharpness cost and log-barrier ($\lambda_\kappa \ge 0$, $\gamma_2 = 10^{-2}$):} While $\lambda_\kappa \kappa$ penalizes detector sharpness, the normalized interior-point barrier $-\gamma_2 \ln\tilde{u} = -\gamma_2 \ln\!\left(\frac{\kappa - 1/d}{1 - 1/d}\right)$ vanishes at $\kappa = 1$ and diverges as $\kappa \to 1/d^+$, preventing collapse into the uninformative boundary where sample complexity diverges.
\end{enumerate}

\begin{remark}[Equilibrium and Gradient Stability of Adaptive Purity]
\label{rem:stability}
Let $R(\kappa) \equiv \lambda_\kappa \kappa - \gamma_2 \ln\tilde{u}(\kappa)$ denote the purity regularization term in Eq.~\eqref{eq:loss}. On $(1/d, 1]$, $R''(\kappa) = \gamma_2 / (\kappa - 1/d)^2 > 0$, so $R(\kappa)$ is strictly convex with unique unconstrained minimizer $\kappa_{\mathrm{reg}} = \frac{1}{d} + \frac{\gamma_2}{\lambda_\kappa}$. Because $\mathcal{L}_{\mathrm{BCE}} \ge 0$ and $R(\kappa) \to +\infty$ as $\kappa \to 1/d^+$, every sublevel set of the composite objective $\mathcal{L}$ stays bounded strictly away from the uninformative boundary $1/d$. At any interior stationary point $\kappa^* \in (1/d, 1)$, first-order balance gives
\begin{equation}
\left.\frac{\partial \mathcal{L}_{\mathrm{BCE}}}{\partial \kappa}\right|_{\kappa^*} + \lambda_\kappa = \frac{\gamma_2}{\kappa^* - 1/d}.
\label{eq:kappa_eq}
\end{equation}
Whenever sharper measurements reduce classification loss ($\partial \mathcal{L}_{\mathrm{BCE}}/\partial \kappa \le 0$), Eq.~\eqref{eq:kappa_eq} guarantees $\kappa^* \ge \frac{1}{d} + \frac{\gamma_2}{\lambda_\kappa}$ (for $d=3$, $\gamma_2 = 10^{-2}$, and $\lambda_\kappa = 0.4$, $\kappa^* \ge 0.358$), and explains why introducing photon loss---which steepens $|\partial \mathcal{L}_{\mathrm{BCE}}/\partial \kappa|$---shifts $\kappa^*$ strictly upward. Moreover, in the unconstrained logit coordinate $\tilde{\kappa}$, the chain rule $\mathrm{d}\tilde{u}/\mathrm{d}\tilde{\kappa} = \tilde{u}(1-\tilde{u})$ cancels the $1/\tilde{u}$ pole of the log-barrier exactly:
\begin{equation}
\frac{\partial R}{\partial \tilde{\kappa}} = (1 - \tilde{u})\!\left[\left(1 - \frac{1}{d}\right)\lambda_\kappa \tilde{u} - \gamma_2\right] \xrightarrow{\tilde{\kappa} \to -\infty} -\gamma_2 < 0.
\label{eq:logit_grad}
\end{equation}
Thus, whereas an unbarriered sigmoid ($\gamma_2 = 0$) suffers vanishing gradients as $\tilde{\kappa} \to -\infty$, the log-barrier maintains a finite restoring gradient that prevents collapse onto $1/d$. Because joint optimization over $(\Theta, \tilde{\kappa}, \Phi)$ is non-convex (as in general variational quantum circuits and neural networks), global convergence is not guaranteed analytically and is verified empirically across seeds in Sec.~\ref{sec:results}.
\end{remark}

\subsection{Open-System Channels and Variance-Reduced SPSA Optimization}
\label{sec:opt}

Optical attenuation is modeled via a single-mode amplitude-damping (photon-loss) channel $\mathcal{L}_\eta(\rho) = \sum_{k=0}^{d-1} E_k \rho E_k^\dagger$ with transmissivity $\eta \in (0, 1]$ and Kraus operators~\cite{Yeganeh2026}
\begin{equation}
E_k = \sqrt{\frac{(1 - \eta)^k}{k!}}\,\eta^{\hat{n}/2}\,\hat{a}^k, \qquad k = 0, \dots, d-1,
\label{eq:kraus}
\end{equation}
satisfying $\sum_{k=0}^{d-1} E_k^\dagger E_k = \mathbb{I}_d$ on $\mathcal{H}_d$. During noisy inference, $\mathcal{L}_\eta \otimes \mathcal{L}_\eta$ acts after each layer $L_1$ and $L_2$. In our \textit{noise-aware training} protocol, $\eta$ is drawn uniformly from $\mathcal{U}[0.80, 1.00]$ during training updates, while validation early stopping is evaluated at the midpoint transmissivity $\eta_{\mathrm{val}} = 0.90$. To assess realistic bosonic hardware beyond photon loss, we additionally audit trained models against (i)~exact Lindblad pure dephasing ($T_2^*$), $\dot{\rho} = \gamma_\phi \sum_{j=1}^{2}(\hat{n}_j \rho \hat{n}_j - \frac{1}{2}\{\hat{n}_j^2, \rho\})$, which damps Fock coherences as $\rho_{n_1 n_2, m_1 m_2} \mapsto e^{-\gamma_\phi \tau[(n_1 - m_1)^2 + (n_2 - m_2)^2]} \rho_{n_1 n_2, m_1 m_2}$ per layer, and (ii)~asymmetric PNR detector inefficiency modeled by applying $\mathcal{L}_{\eta_{\mathrm{det}}} \otimes \mathcal{L}_{\eta_{\mathrm{det}}}$ immediately prior to readout.

Optimization alternates backpropagation with Adam ($\mathrm{lr} = 3\times 10^{-3}$, cosine-annealed to $3\times 10^{-4}$) for $\Phi$ and variance-reduced SPSA with Adam ($\mathrm{lr}_q = 6\times 10^{-3}$, scaled by $4\times$ for $\tilde{\kappa}$, cosine-annealed to $15\%$) for $(\Theta, \tilde{\kappa})$. After a $2$-epoch classical warm-up, each SPSA step averages $k=5$ Bernoulli perturbations $\bm{\Delta}_m \in \{-1, +1\}^P$ ($c = 0.05$ for $\Theta$, $0.20$ for $\tilde{\kappa}$, cosine-annealed to $40\%$) using \textit{common random numbers} (identical shot-noise seed and frozen $\eta$ across $\Theta \pm c\bm{\Delta}_m$) with gradient norm clipping ($\|\bm{g}\|_2 \le 2.0$). To avoid both near-identity saddle points (in ultra-unsharp or single-MUM regimes) and excessive initial entanglement scrambling (in sharp multi-MUM regimes), we perform a brief $6$-epoch validation-only basin probe selecting between a near-identity initialization ($|\theta_i| \le 0.04$) and a moderate interferometric initialization ($\theta_{\mathrm{BS},1} \in [0.55, 0.95]$), followed by a $4$-epoch classical head polish on the validation-optimal circuit. For strict fairness, all no-QNN MLP baselines ($U(\Theta) = \mathbb{I}$) use the exact same PyTorch head, feature scaling, and $4$ extra epochs.

\begin{figure*}[t]
\centering
\includegraphics[width=0.96\textwidth]{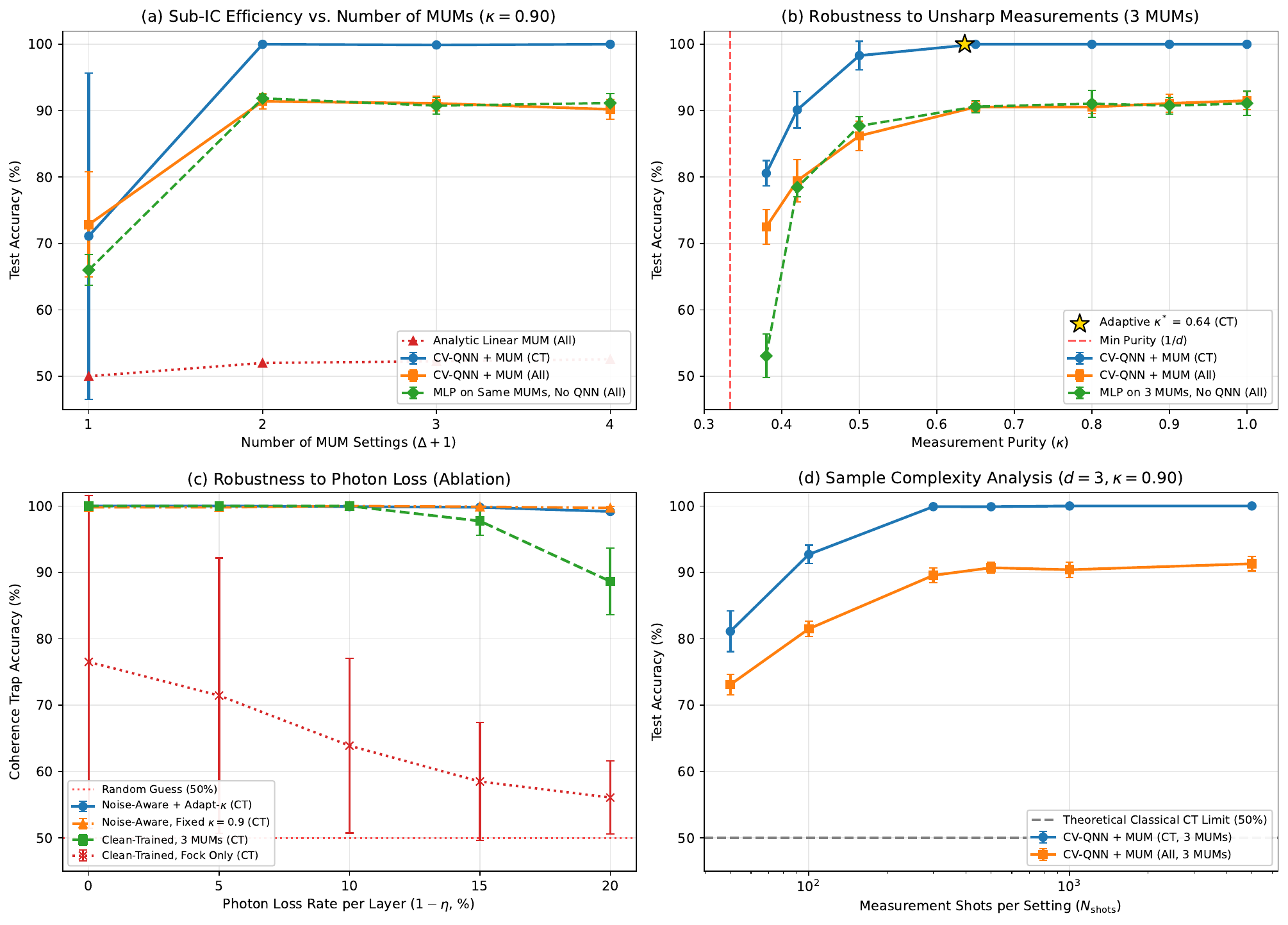}
\caption{Five-seed performance of the hybrid CV-QNN+MUM classifier ($d=3$, $N=2000$ per seed, $N_{\mathrm{shots}} = 1000$; error bars denote $\pm 1$ standard deviation across five independent dataset splits). (a)~Test accuracy vs.\ number of correlated MUM settings $\Delta + 1$ ($\kappa = 0.90$), compared against the no-QNN MLP on identical MUMs and the analytic linear MUM witness. (b)~Robustness across fixed purities $\kappa \in [0.38, 1.00]$ ($3$ MUMs), demonstrating a $+19.45\%$ overall ($+32.97\%$ Coherence Trap) advantage over the no-QNN MLP at $\kappa = 0.38$; the gold star denotes adaptive purity ($\lambda_\kappa = 0.4$, $\kappa^* = 0.636$). (c)~Ablated Coherence Trap accuracy under Kraus photon loss ($0\%$--$20\%$ per layer), comparing Clean-Trained Fock Only ($\Delta=0$), Clean-Trained $3$-MUM, Noise-Aware Fixed ($\kappa=0.90$), and Noise-Aware Adaptive-$\kappa$ ($\lambda_\kappa = 0.4$, $\kappa^* = 0.687$). (d)~Finite-shot sample complexity vs.\ $N_{\mathrm{shots}}$ per setting ($3$ MUMs, $\kappa=0.90$).}
\label{fig:results}
\end{figure*}

\section{Numerical Experiments}
\label{sec:results}

\subsection{Purity-Balanced Dataset and Controlled OOD Bound Entanglement Protocol}

All $d=3$ ($D=9$) benchmarks are averaged across five independent random seeds ($\{42, 101, 202, 303, 404\}$), generating a fresh $N=2000$ class-balanced dataset ($60\%/20\%/20\%$ train/val/test, batch size $32$, up to $30$ epochs, patience $8$) for each seed. Half of the dataset comprises \textit{Coherence Trap} (CT) pairs~\cite{Yeganeh2026}: entangled superpositions $\ket{\psi} = (\ket{a,b} + e^{i\phi}\ket{a',b'})/\sqrt{2}$ ($a\ne a'$, $b\ne b'$) and separable mixtures $\frac{1}{2}(\ketbra{a,b}{a,b} + \ketbra{a',b'}{a',b'})$ with identical Fock-basis histograms Because $a \neq a'$ and $b \neq b'$, every Coherence Trap pair also satisfies $\mathrm{Tr}_A[\rho_{\mathrm{ent}} - \rho_{\mathrm{sep}}] = \mathrm{Tr}_B[\rho_{\mathrm{ent}} - \rho_{\mathrm{sep}}] = 0$, placing these states directly in the equal-marginal regime of Proposition~\ref{prop:contraction} [Eq.~\eqref{eq:bound_tight}] and Lemma~\ref{lem:sample}. The remaining half comprises diverse \textit{Standard} (Std) families: entangled two-mode squeezed vacuum states, entangled isotropic states ($\alpha \in [1/(d+1)+0.08, 0.85]$), and depolarized Haar-random entangled states with negativity $\mathcal{N}(\rho) = (\|\rho^{T_B}\|_1 - 1)/2 > 0.05$, balanced against separable pure product states ($30\%$), high-rank convex separable mixtures of up to $D+2$ product states ($35\%$), and locally rotated separable isotropic states ($\alpha \in [0, 1/(d+1)]$, $35\%$). Including separable isotropic and high-rank mixtures ensures complete purity overlap across classes ($\mathrm{Tr}(\rho^2) \in [0.111, 1.000]$ for separable vs.\ $[0.209, 1.000]$ for entangled), eliminating low-purity shortcuts.

To audit true OOD generalization on bound entanglement, zero PPT entangled states enter training or validation. Each seed evaluates a balanced OOD suite consisting of: (i)~$120$ PPT bound entangled states split equally between locally Haar-rotated copies of the rank-$5$ state in Eq.~(44) of Ref.~\cite{Salehi2021} ($\mathrm{Tr}(\rho^2)=0.20$) and the rank-$4$ Tiles unextendible product basis (UPB) state~\cite{Bennett1999} ($\mathrm{Tr}(\rho^2)=0.25$), all having $\mathcal{N}(\rho) < 10^{-12}$; and (ii)~$120$ purity-matched separable OOD controls ($\mathrm{Tr}(\rho^2) \in [0.111, 0.356]$, mean $0.188$) combining separable isotropic states and uniform mixtures of $4$--$9$ random product states. We report overall test accuracy, CT and Std sub-accuracies, test false-positive rate (FPR), area under the receiver operating characteristic curve (AUC), OOD-PPT true-positive rate, OOD separable control FPR (OOD-SepFPR), and balanced OOD accuracy $\mathrm{OOD\text{-}Bal} = \frac{1}{2}[\mathrm{TPR}_{\mathrm{PPT}} + (1 - \mathrm{FPR}_{\mathrm{Sep}})]$.

\subsection{Sub-IC Benchmarks and Fair Classical Ablations}

Table~\ref{tab:exp1} and Fig.~\ref{fig:results}(a) compare our hybrid CV-QNN+MUM classifier ($\kappa = 0.90$, $N_{\mathrm{shots}} = 1000$) against: (i)~classical radial-basis-function (RBF) SVM and MLP baselines trained on Fock-basis histograms ($\Delta = 0$, $\kappa = 1.0$); (ii)~the fixed analytic linear witness $\mathcal{W}_{\mathrm{MUM}}$ in Eq.~\eqref{eq:analytic_witness}; and (iii)~ the matched no-QNN classical ablations (SVM (no QNN) and MLP (no QNN)) trained on \textit{identical} finite-shot MUM histograms.

\begin{table*}[t]
\caption{Five-seed test performance ($d=3$, $N=2000$ per seed, $N_{\mathrm{shots}}=1000$, $\kappa=0.90$ for MUM models) comparing Fock-histogram baselines, the analytic linear MUM witness, no-QNN classical ablations on identical MUM readouts, and the hybrid CV-QNN+MUM classifier. Numbers in parentheses in the OOD-PPT column give the Eq.~(44)/Tiles UPB breakdown. Uncertainties ($\pm 1$ standard deviation across five seeds) are shown for overall accuracy of all trained models and for CV-QNN+MUM sub-metrics.}
\label{tab:exp1}
\footnotesize
\begin{ruledtabular}
\begin{tabular}{lcccccccc}
Model / Readout & \shortstack{Overall\\(\%)} & \shortstack{CT\\(\%)} & \shortstack{Std\\(\%)} & \shortstack{FPR\\(\%)} & AUC & \shortstack{OOD-PPT\\(\%)} & \shortstack{OOD-Sep\\FPR (\%)} & \shortstack{OOD-Bal\\(\%)} \\
\hline
SVM (Fock Hist.) & $63.05 \pm 1.02$ & $44.13$ & $80.95$ & $27.80$ & $0.679$ & $20.67$ & $2.17$ & $59.25$ \\
MLP (Fock Hist.) & $67.05 \pm 2.23$ & $46.15$ & $86.87$ & $35.80$ & $0.782$ & $58.00$ & $16.17$ & $70.92$ \\
\hline
Linear MUM ($2$) & $52.00$ & $52.04$ & $51.93$ & $0.00$ & ---  & $0.00$ & $0.00$ & $50.00$ \\
SVM, no QNN ($2$) & $91.75 \pm 1.01$ & $100.00$ & $83.83$ & $6.70$ & $0.967$ & $38.33$ & $9.33$ & $64.50$ \\
MLP, no QNN ($2$) & $91.85 \pm 0.66$ & $100.00$ & $84.06$ & $8.20$ & $0.977$ & $56.00$ & $12.17$ & $71.92$ \\
CV-QNN+MUM ($2$) & $91.40 \pm 1.14$ & $100.00 \pm 0.00$ & $83.21 \pm 2.48$ & $8.30 \pm 1.99$ & $0.977$ & $58.3$ ($54.3/62.3$) & $12.17$ & $73.08$ \\
\hline
Linear MUM ($3$) & $52.25$ & $52.04$ & $52.41$ & $0.00$ & ---  & $0.00$ & $0.00$ & $50.00$ \\
SVM, no QNN ($3$) & $91.05 \pm 0.89$ & $100.00$ & $82.53$ & $7.90$ & $0.974$ & $29.17$ & $7.83$ & $60.67$ \\
MLP, no QNN ($3$) & $90.75 \pm 1.24$ & $100.00$ & $81.96$ & $11.00$ & $0.974$ & $59.83$ & $10.67$ & $74.58$ \\
CV-QNN+MUM ($3$) & $91.10 \pm 1.12$ & $99.89 \pm 0.22$ & $82.67 \pm 2.90$ & $9.20 \pm 2.66$ & $0.974$ & $59.5$ ($63.3/55.7$) & $11.00$ & $74.25$ \\
\hline
Linear MUM ($4$) & $52.55$ & $52.04$ & $52.98$ & $0.00$ & ---  & $0.00$ & $0.00$ & $50.00$ \\
SVM, no QNN ($4$) & $89.45 \pm 0.80$ & $100.00$ & $79.45$ & $9.90$ & $0.972$ & $28.83$ & $7.00$ & $60.92$ \\
MLP, no QNN ($4$) & $91.15 \pm 1.39$ & $100.00$ & $82.74$ & $10.20$ & $0.975$ & $55.50$ & $7.00$ & $74.25$ \\
CV-QNN+MUM ($4$) & $90.20 \pm 1.47$ & $100.00 \pm 0.00$ & $80.85 \pm 3.32$ & $11.10 \pm 3.72$ & $0.973$ & $60.2$ ($64.7/55.7$) & $9.50$ & $75.33$ \\
\end{tabular}
\end{ruledtabular}
\end{table*}

Table~\ref{tab:exp1} shows two main trends. First, replacing Fock histograms with just $2$--$3$ correlated MUM settings already lifts overall accuracy from $63.05\%$--$67.05\%$ to $\approx 91.1\%$--$91.8\%$ ($\mathrm{AUC} \approx 0.974$--$0.977$), with test FPR dropping from $27.8\%$--$35.8\%$ to $8.3\%$--$9.2\%$ and CT accuracy reaching $99.9\%$--$100.0\%$. On OOD bound entanglement, once the purity shortcut is eliminated, CV-QNN + MUM detects $58.3\%$--$60.2\%$ of unseen locally rotated PPT states while keeping OOD-SepFPR low ($9.5\%$--$12.2\%$), yielding a balanced OOD accuracy up to $75.33\%$ (versus $50.00\%$ for the linear MUM witness and $60.92\%$ for the $4$-MUM SVM).

Second, Table~\ref{tab:exp1} shows that at high detector sharpness ($\kappa = 0.90$) on standard CT states, which are blind only to the computational basis ($b=0$) and already visible once the Fourier basis ($b=1$) is included, CV-QNN + MUM and MLP (no QNN) perform statistically identically for $\Delta + 1 \ge 2$ (while at $\Delta + 1 = 1$, CV-QNN outperforms MLP by $72.85\%$ vs.\ $66.00\%$ overall and $71.10\%$ vs.\ $43.75\%$ on CT). As established below, however, coherent CV-QNN preprocessing becomes essential in two physically critical regimes: (i)~when correlations lie inside the sub-IC kernel $\mathcal{K}_\Delta$, and (ii)~under strongly unsharp detectors near $\kappa \to 1/d^+$.

\subsection{Operational Proof of Coherent Advantage: The Sub-IC Kernel Trap ($\mathcal{K}_\Delta$)}

To directly test the kernel-breaking prediction of Lemma~\ref{lem:kerr} for the sub-IC null space $\mathcal{K}_\Delta$ [Eq.~\eqref{eq:kernel}], we construct a $d=3$ \textit{Sub-IC Kernel Trap} benchmark ($N=1600$ per seed across $5$ seeds) of purity-matched entangled and separable states whose exact outcome distributions are exact uniform ($p_{n_1,n_2}^{(b)} \equiv 1/9$ to $< 10^{-12}$) across \textit{all four} correlated MUM settings ($b=0,1,2,3$):
\begin{align}
\rho_{\mathrm{ent}} &= (1-q)\!\left[\frac{1}{2}(\mathbb{I}_3 \otimes W)\ketbra{\Phi^+}{\Phi^+}(\mathbb{I}_3 \otimes W^\dagger) + \frac{\mathbb{I}_9}{18}\right] + q\frac{\mathbb{I}_9}{9}, \nonumber \\
\rho_{\mathrm{sep}} &= (1-q)\!\left[\frac{1}{3}\sum_{n=0}^{2} \ketbra{e_n^{(b_1)}}{e_n^{(b_1)}} \otimes \ketbra{e_{\pi(n)}^{(b_2)}}{e_{\pi(n)}^{(b_2)}}\right] + q\frac{\mathbb{I}_9}{9},
\label{eq:kernel_trap}
\end{align}
where $\ket{\Phi^+} = \frac{1}{\sqrt{3}}\sum_{n=0}^{2}\ket{n,n}$, $q \sim \mathcal{U}[0, 0.25]$, $W = X^j Z^k U^{(1)}$ ($j,k \in \{0,1,2\}$) runs over the nine Weyl--Heisenberg-shifted Fourier unitaries that act as fixed-point-free derangements of the four MUBs, $\pi$ is a random permutation, and $(b_1, b_2)$ satisfies $b_1 \ne \bar{b}_2$ (accounting for complex conjugation of mode $1$, where $\bar{2} = 3$ and $\bar{3} = 2$). By construction, $\mathrm{Tr}(\rho_{\mathrm{ent}}^2) \equiv \mathrm{Tr}(\rho_{\mathrm{sep}}^2)$, $\mathcal{N}(\rho_{\mathrm{ent}}) > 0.05$, and $\rho_{\mathrm{ent}} - \rho_{\mathrm{sep}} \in \mathcal{K}_3$.
Even when granted \textit{all four} sharp projective MUBs ($\Delta + 1 = 4$, $\kappa = 1.0$), classical classifiers without quantum preprocessing fail completely: MLP (no QNN) scores $50.12 \pm 1.29\%$ and SVM (no QNN) scores $49.69 \pm 3.85\%$. By contrast, using only \textit{three} unsharp MUM settings ($\Delta + 1 = 3$, $\kappa = 0.90$), the hybrid CV-QNN + MUM classifier rotates the hidden correlations out of $\mathcal{K}_\Delta$ and achieves $\mathbf{99.88 \pm 0.15\%}$ test accuracy with only $\mathbf{0.25\%}$ FPR.

We note a distinction between our two quantum-advantage regimes: in the Kernel Trap of Eq.~\eqref{eq:kernel_trap}, the hidden correlations can in principle be exposed by a known local basis rotation $\mathbb{I}_3 \otimes (U^{(1)})^\dagger$, so the CV-QNN's advantage lies in adaptively discovering an effective measurement rotation from data without prior knowledge of $W$. By contrast, in the strongly unsharp regime examined next (Proposition~\ref{prop:contraction} and Lemma~\ref{lem:sample}), no local unitary $U_A \otimes U_B$ can break equal single-mode marginals, making the non-local entangling beamsplitter mathematically necessary.

\subsection{Unsharp Detectors, Adaptive Purity, and Training Dynamics}

Figure~\ref{fig:results}(b) sweeps the fixed measurement purity $\kappa \in [0.38, 1.00]$ for $3$ correlated MUMs. In the moderately sharp regime ($\kappa \ge 0.65$), both CV-QNN + MUM and MLP (no QNN) saturate near $90.6\%$--$91.5\%$ overall ($100.0\%$ CT, $\mathrm{FPR} \approx 9.1\%$--$9.7\%$). Near the maximally mixed boundary $1/d = 0.333$, however, the two models separate in agreement with Proposition~\ref{prop:contraction} and Lemma~\ref{lem:sample}: at $\kappa = 0.38$, MLP (no QNN) collapses to $53.05\%$ overall ($47.61\%$ CT) because the quadratic $s(\kappa)^2$ attenuation of equal-marginal CT states is buried beneath $1000$-shot noise, whereas CV-QNN + MUM maintains $\mathbf{72.50 \pm 2.64\%}$ overall and $\mathbf{80.58\%}$ CT accuracy (gains of $+19.45$ and $+32.97$ percentage points) by activating the linear $O(s(\kappa))$ marginal channel.

When $\kappa$ is co-optimized with resource penalty $\lambda_\kappa = 0.4$ [gold star in Fig.~\ref{fig:results}(b)], the five-seed mean purity relaxes from $\kappa_{\mathrm{init}} = 0.90$ to $\kappa^* = 0.636 \pm 0.018$, retaining $90.35 \pm 1.11\%$ overall accuracy, $100.00\%$ CT accuracy, and $9.70\%$ FPR, statistically indistinguishable from ideal projective MUBs ($\kappa = 1.00$: $91.50 \pm 1.32\%$).

\begin{figure*}[t]
\centering
\includegraphics[width=0.96\textwidth]{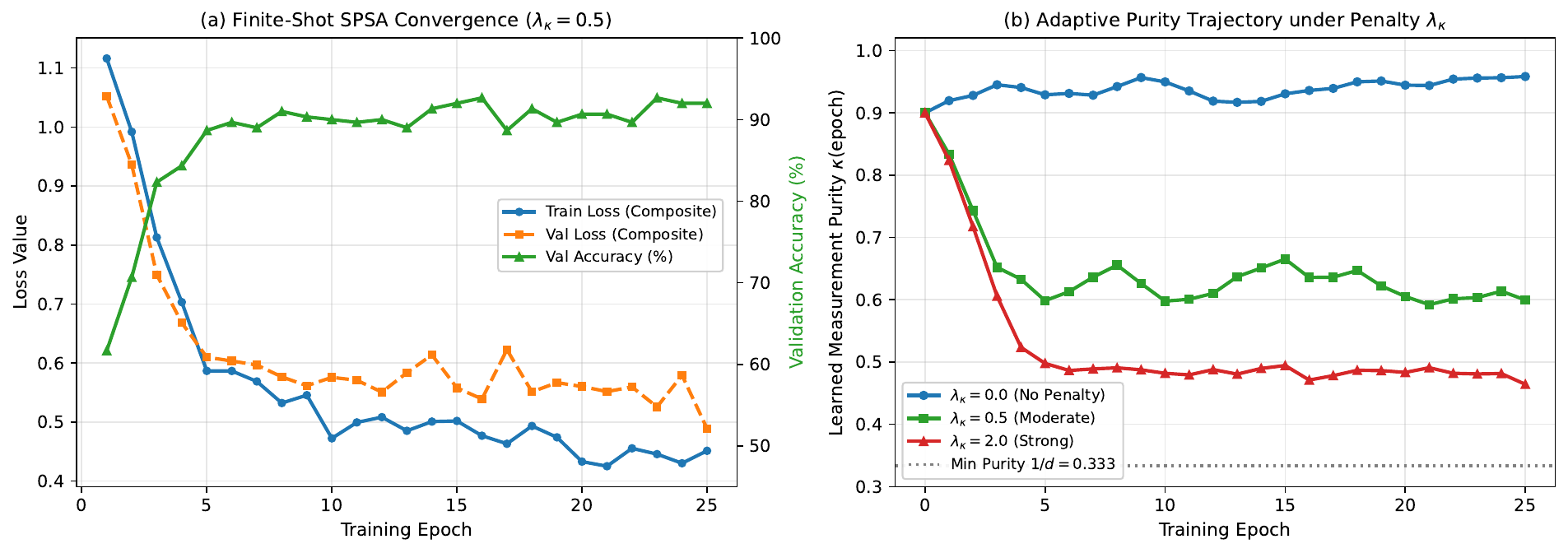}
\caption{Training dynamics of the adaptive-purity CV-QNN+MUM ($d=3$, $3$ MUM settings, $N_{\mathrm{shots}}=1000$, initialized at $\kappa_0 = 0.90$ with $\mathrm{lr}_q = 6\times 10^{-3}$). (a)~Smooth convergence of composite training loss, validation loss, and validation accuracy under variance-reduced CRN-SPSA ($\lambda_\kappa = 0.5$), saturating above $90\%$ within $10$ epochs. (b)~Evolution of $\kappa(\mathrm{epoch})$ under three penalties $\lambda_\kappa \in \{0.0, 0.5, 2.0\}$: without penalty ($\lambda_\kappa = 0.0$), SPSA drives $\kappa$ monotonically upward toward $\approx 0.96$; under $\lambda_\kappa = 0.5$ and $2.0$, $\kappa$ settles cleanly near $0.60$ and $0.47$, kept safely above the $1/d = 0.333$ boundary by the log-barrier $\gamma_2$.}
\label{fig:dynamics}
\end{figure*}

Figure~\ref{fig:dynamics} illustrates the finite-shot SPSA optimization dynamics on a representative single-seed run ($\mathrm{seed}=42$, $\kappa_0=0.90$, $\mathrm{lr}_q = 6\times 10^{-3}$). For $\lambda_\kappa = 0.5$ [Fig.~\ref{fig:dynamics}(a)], both training and validation losses decrease smoothly and validation accuracy exceeds $90\%$ within $10$ epochs. Figure~\ref{fig:dynamics}(b) confirms consistent gradient flow into $\tilde{\kappa}$: with $\lambda_\kappa = 0.0$, SPSA increases $\kappa$ monotonically toward $\approx 0.96$ as expected theoretically; under $\lambda_\kappa = 0.5$ and $2.0$, $\kappa$ relaxes smoothly to $\approx 0.60$ and $\approx 0.47$, respectively, while the log-barrier $-\gamma_2 \ln\tilde{u}$ keeps $\kappa$ well above $1/d = 0.333$, consistent with Remark~\ref{rem:stability} [Eq.~\eqref{eq:logit_grad}].
\subsection{Photon-Loss Resilience and Noise-Driven Purity Self-Adaptation}

Table~\ref{tab:loss} and Fig.~\ref{fig:results}(c) present a full ablation under per-layer Kraus photon loss $1 - \eta \in [0\%, 20\%]$, isolating the contributions of (i)~MUM readout vs.\ Fock-only readout (Fock-Clean, $\Delta=0$), (ii)~noise-aware training with fixed purity (NA-Fixed, $\kappa=0.90$), and (iii)~noise-aware training with adaptive purity (NA-Adapt, $\lambda_\kappa = 0.4$).

\begin{table*}[t]
\caption{Five-seed photon-loss ablation ($d=3$, $N_{\mathrm{shots}}=1000$) comparing Clean-Trained Fock-Only ($\Delta=0$, $\kappa=1.0$), Clean-Trained $3$-MUM ($\kappa=0.90$), Noise-Aware Fixed ($\kappa=0.90$), and Noise-Aware Adaptive-$\kappa$ ($\lambda_\kappa = 0.4$, converging to $\kappa^* = 0.687 \pm 0.025$).}
\label{tab:loss}
\begin{ruledtabular}
\begin{tabular}{cccccccc}
 & Fock-Clean (\%) & \multicolumn{2}{c}{3-MUM Clean (\%)} & \multicolumn{2}{c}{NA-Fixed ($\kappa=0.90$) (\%)} & \multicolumn{2}{c}{NA-Adapt ($\kappa^*=0.687$) (\%)} \\
\cmidrule(lr){2-2}\cmidrule(lr){3-4}\cmidrule(lr){5-6}\cmidrule(lr){7-8}
Loss $1-\eta$ & CT & Overall & CT & Overall & CT & Overall & CT \\
\hline
$0\%$  & $76.5$ & $91.7$ & $100.0$ & $90.6$ & $99.8$  & $90.4$ & $100.0$ \\
$5\%$  & $71.5$ & $89.9$ & $100.0$ & $91.2$ & $99.8$  & $90.3$ & $100.0$ \\
$10\%$ & $63.9$ & $88.4$ & $100.0$ & $91.2$ & $100.0$ & $88.9$ & $99.9$  \\
$15\%$ & $58.5$ & $83.4$ & $97.7$  & $90.5$ & $99.9$  & $90.1$ & $99.8$  \\
$20\%$ & $56.1$ & $76.2$ & $88.6$  & $89.2$ & $99.7$  & $89.1$ & $99.2$  \\
\end{tabular}
\end{ruledtabular}
\end{table*}

Table~\ref{tab:loss} separates the effect of MUM readout from noise-aware training. First, even without noise-aware training, replacing Fock-only readout (Fock-Clean: $56.1\%$ CT at $20\%$ loss) with $3$ correlated MUMs (3-MUM Clean: $88.6\%$ CT at $20\%$ loss) dramatically strengthens baseline attenuation resilience by distributing phase information across unbiased bases. Second, noise-aware training removes nearly all remaining degradation: at $20\%$ loss per layer, NA-Fixed maintains $99.7\%$ CT ($89.2\%$ overall) and NA-Adapt maintains $99.2\%$ CT ($89.1\%$ overall), improving overall accuracy by $+12.9$ percentage points over 3-MUM Clean. In accordance with the stationarity condition in Remark~\ref{rem:stability} [Eq.~\eqref{eq:kappa_eq}], under the same sharpness penalty $\lambda_\kappa = 0.4$, introducing photon loss shifts the five-seed learned purity upward from $\kappa^* = 0.636 \pm 0.018$ (noiseless) to $\kappa^* = 0.687 \pm 0.025$ (noisy), compensating for amplitude-damping attenuation while still relaxing detector sharpness well below $\kappa = 1$.

Figure~\ref{fig:results}(d) confirms low finite-shot sample complexity for the $3$-MUM model ($\kappa = 0.90$): strong separation above the $50\%$ classical CT limit already appears at $N_{\mathrm{shots}} = 50$ ($81\%$ CT, $73\%$ overall) and saturates cleanly by $N_{\mathrm{shots}} = 300$--$1000$.

\subsection{Open-System and Fock-Truncation Physical Audits}
\label{sec:audits}

To verify physical fidelity beyond idealized truncated photon loss, we audit the five clean-trained $3$-MUM models ($d=3, \kappa=0.90$) across three independent hardware-realism tests:
\begin{enumerate}
    \item \textit{Extended Fock-space truncation audit ($d_{\mathrm{sim}} = 12$):} Embedding $d=3$ test states into a $12\times 12$ ($D_{\mathrm{sim}} = 144$) two-mode Hilbert space and applying the learned parameters $\Theta^*$ via OpticalLayer(d=12) yields a mean two-mode out-of-subspace leakage of only $P_{\mathrm{leak}} = 4.46\%$ across seeds ($1.23\%$--$6.87\%$), with small physical amplitudes ($\max|r| \le 0.139$, $\max|\alpha| \le 0.233$). The regularizer $\gamma_1 \mathcal{P}_{\mathrm{leak}}(\Theta)$ thus keeps the variational circuit within the low-leakage bosonic regime.
    \item \textit{Pure dephasing ($T_2^*$) sensitivity:} Applying the exact Lindblad pure-dephasing channel after each layer with dimensionless rate $\gamma_\phi \tau \in \{0.00, 0.05, 0.10, 0.15, 0.20\}$ yields overall (CT) accuracies of $90.70\%$ ($100.00\%$), $86.55\%$ ($95.47\%$), $74.15\%$ ($78.58\%$), $65.55\%$ ($68.57\%$), and $59.65\%$ ($62.19\%$). High-fidelity certification is therefore sustained whenever per-layer dephasing satisfies $\gamma_\phi \tau \lesssim 0.05$.
    \item \textit{Asymmetric PNR detector inefficiency ($\eta_{\mathrm{det}}$):} Applying photon loss $\mathcal{L}_{\eta_{\mathrm{det}}} \otimes \mathcal{L}_{\eta_{\mathrm{det}}}$ directly before readout for $\eta_{\mathrm{det}} \in \{1.00, 0.95, 0.90, 0.85, 0.80\}$ degrades overall accuracy by only $3.45$ percentage points ($91.00 \pm 0.71\% \to 87.55 \pm 1.62\%$) while CT accuracy stays at $99.79\%$--$100.00\%$, confirming robustness to realistic asymmetric detector loss in addition to isotropic unsharpness $\kappa$.
\end{enumerate}

\begin{table*}[t]
\caption{Fixed-resource dimensionality scaling ($L=2$ layers, $3$ correlated MUM settings, $N_{\mathrm{shots}}=1000$, $5$ seeds) for the noise-aware adaptive-$\kappa$ CV-QNN+MUM ($\lambda_\kappa = 0.2$). CT denotes Coherence Trap; OOD-PPT, OOD-SepFPR, and OOD-Bal evaluate bound entanglement vs.\ purity-matched separable controls.}
\label{tab:scaling}
\begin{ruledtabular}
\begin{tabular}{cccccccccc}
$d$ & $D$ & Learned $\kappa^*$ & $0\%$ All (\%) & $0\%$ CT (\%) & $10\%$ All (\%) & $10\%$ CT (\%) & OOD-PPT (\%) & OOD-SepFPR (\%) & OOD-Bal (\%) \\
\hline
$3$ & $9$  & $0.871 \pm 0.022$ & $91.19 \pm 1.48$ & $99.88 \pm 0.25$ & $91.56 \pm 0.63$ & $100.00 \pm 0.00$ & $78.60 \pm 6.97$  & $18.00 \pm 2.83$ & $80.3$ \\
$4$ & $16$ & $0.835 \pm 0.063$ & $86.81 \pm 4.25$ & $94.88 \pm 3.29$ & $86.37 \pm 4.87$ & $94.14 \pm 3.85$  & $37.20 \pm 6.49$  & $16.60 \pm 3.98$ & $60.3$ \\
$5$ & $25$ & $0.829 \pm 0.059$ & $85.50 \pm 3.44$ & $90.30 \pm 2.92$ & $86.62 \pm 4.43$ & $90.64 \pm 3.98$  & $37.00 \pm 15.91$ & $16.60 \pm 1.62$ & $60.2$ \\
\end{tabular}
\end{ruledtabular}
\end{table*}

\subsection{Fixed-Resource Dimensionality Scaling ($d = 3, 4, 5$)}

Table~\ref{tab:scaling} evaluates the noise-aware adaptive-$\kappa$ architecture ($\lambda_\kappa = 0.2$, trained with $\eta \sim \mathcal{U}[0.85, 1.00]$ and $N=1600$ per seed across $5$ seeds for 25 epochs) at Fock cutoffs $d \in \{3, 4, 5\}$ ($D \in \{9, 16, 25\}$) while keeping circuit depth ($L=2$), readout budget ($3$ correlated MUMs), and shot budget ($N_{\mathrm{shots}}=1000$) fixed. For $d=4, 5$, the OOD-PPT states are formed by isometrically embedding the $3\times 3$ Eq.~(44) and Tiles UPB states into the $\{0,1,2\}^{\otimes 2}$ subspace prior to applying $U(d) \otimes U(d)$ local Haar rotations, paired with $d\times d$ purity-matched separable controls.

Even though the fraction of the two-mode operator space covered by $3$ correlated MUMs shrinks from $30.0\%$ ($d=3$) to $17.6\%$ ($d=4$) and $11.5\%$ ($d=5$) while $1000$ shots are spread over $25$ outcomes instead of $9$, overall accuracy stays high at $86.81\%$ ($d=4$) and $85.50\%$ ($d=5$), with CT accuracy exceeding $90\%$ and negligible degradation between $0\%$ and $10\%$ photon loss ($85.50\%$ vs.\ $86.62\%$ at $d=5$). Meanwhile, the drop in balanced OOD bound-entanglement detection from $80.3\%$ ($d=3$) to $60.2\%$ ($d=5$) reflects the shrinking operator-space coverage and indicates that scaling circuit depth $L$ and readout settings $\Delta + 1 \propto O(d)$ is necessary for high-dimensional bound entanglement certification. At the default decision boundary $W_{\Theta,\Phi}(\rho) < 0$, the OOD separable false-positive rate remains $16.6\%$--$18.0\%$ across $d \in \{3, 4, 5\}$. When conservative entanglement certification is prioritized over recall, shifting the threshold to $W_{\Theta,\Phi}(\rho) < -\tau$ ($\tau > 0$) suppresses FPR at the cost of reduced PPT sensitivity.

\section{Discussion and Experimental Feasibility}
\label{sec:discussion}

Realizing the pre-measurement MUB unitaries $U^{(b)}$ in the Fock representation (such as the $d=3$ discrete Fourier transform $U^{(1)}$) requires non-Gaussian Fock-state control beyond passive linear optics. Our architecture is therefore directly matched to bosonic qudit platforms with universal Fock-space control, most notably superconducting circuit QED cavities dispersively coupled to transmon ancillas and trapped-ion motional modes~\cite{Bangar2023}. In superconducting 3D cavities, selective number-dependent arbitrary phase (SNAP) gates interleaved with cavity displacements synthesize both the $L=2$ variational layers (with small amplitudes $|r| \lesssim 0.14$, $|\alpha| \lesssim 0.23$) and the $d$-dimensional MUB unitaries. Typical cQED parameters feature cavity lifetimes $T_1 \sim 0.1$--$1\,\mathrm{ms}$, dephasing times $T_2^* \sim 50$--$200\,\mu\mathrm{s}$, and SNAP+displacement layer durations $\tau_{\mathrm{layer}} \sim 1$--$2\,\mu\mathrm{s}$, corresponding to per-layer photon loss $1-\eta \approx \tau_{\mathrm{layer}}/T_1 \lesssim 2\%$ and dephasing $\gamma_\phi \tau_{\mathrm{layer}} \approx \tau_{\mathrm{layer}}/T_2^* \lesssim 0.04$, well within the high-accuracy operating windows established by our noise-aware protocol ($1-\eta \le 20\%$) and dephasing audit ($\gamma_\phi \tau \lesssim 0.05$). Furthermore, tolerance to isotropic unsharpness down to $\kappa \approx 0.64$ and asymmetric readout inefficiency $\eta_{\mathrm{det}} = 0.80$ directly accommodates finite dispersive readout fidelity.

Two open questions merit future study. While our $d=3,4,5$ benchmarks confirm smooth convergence at shallow depth ($L=2$), assessing trainability and gradient variance scaling against barren plateaus in deeper multipartite networks ($M \ge 3$) will require tensor-network or hardware-in-the-loop studies. In addition, turning a learned neural classification boundary into a certified entanglement witness with zero FPR over all separable states requires a post-training certification step (e.g., via semidefinite programming or convex-hull verification).

\section{Conclusion}
\label{sec:conclusion}

We have developed a noise-resilient hybrid quantum-classical approach to entanglement detection that replaces abstract IC readouts with an explicit sub-IC family of arbitrary-purity mutually unbiased measurements, $\kappa \in (1/d, 1]$. On the analytical side, Proposition~\ref{prop:contraction} establishes tight, saturable contraction bounds showing that probability differences for equal-marginal states scale as $(\kappa d - 1)/[4(d-1)]$. Combining these bounds with Le Cam and Hoeffding inequalities (Lemma~\ref{lem:sample}), we showed that non-local preprocessing improves finite-shot sample complexity near $\kappa \to 1/d^+$ from $\Omega((\kappa - 1/d)^{-2})$ to $O((\kappa - 1/d)^{-1})$. We further proved that a single Kerr gate $K_1(2\pi/3)$ maps maximally entangled states out of the four-MUM null space $\mathcal{K}_3$ (Lemma~\ref{lem:kerr}), established expressivity guarantees for arbitrary-purity MUM models (Proposition~\ref{prop:expressivity}), and analyzed the equilibrium and non-vanishing logit gradient of the log-barrier purity regularizer (Remark~\ref{rem:stability}).

Our five-seed numerical benchmarks ($N_{\mathrm{shots}} = 1000$) isolate where coherent preprocessing matters when compared fairly against classical baselines on identical MUM data. On the sub-IC Kernel Trap, the CV-QNN+MUM classifier reaches $99.88\%$ accuracy, while no-QNN MLPs using all four sharp MUBs remain at $50.12\%$. In the strongly unsharp regime ($\kappa = 0.38$), coherent preprocessing gains $+19.45\%$ overall and $+32.97\%$ on Coherence Trap states over the no-QNN MLP. On unseen PPT bound entangled states evaluated against purity-matched separable controls, the classifier achieves $74.3\%$--$75.3\%$ balanced OOD accuracy. Under Kraus photon loss with a fixed sharpness penalty ($\lambda_\kappa = 0.4$), the adaptive purity shifts automatically from $\kappa^* = 0.636$ (noiseless) to $\kappa^* = 0.687$ (noisy), keeping Coherence Trap accuracy at $99.2\%$ even at $20\%$ loss per layer. Finally, fixed-resource scaling preserves $85.5\%$ overall ($>90\%$ Coherence Trap) accuracy up to $d=5$ ($D=25$), and hardware audits confirm low Fock-truncation leakage ($4.46\%$ at $d_{\mathrm{sim}} = 12$), tolerance to asymmetric PNR loss down to $\eta_{\mathrm{det}} = 0.80$, and resilience to pure dephasing for $\gamma_\phi\tau \lesssim 0.05$.

\section*{AI Use Disclosure}
During the preparation of this manuscript, the author used Google Gemini (2026 web release) to assist with English language editing, LaTeX formatting, debugging of Python simulation scripts, and structuring diagnostic numerical checks. The author formulated all scientific questions, independently executed all numerical simulations, verified all analytical derivations and statistical outputs, reviewed and edited every section of the manuscript, and takes full responsibility for the accuracy and integrity of the published work. All figures were generated programmatically in Matplotlib directly from verified simulation data without generative image synthesis.


%

\begin{thebibliography}{99}

\bibitem{Horodecki2009}
R. Horodecki, P. Horodecki, M. Horodecki, and K. Horodecki, Quantum entanglement, Rev. Mod. Phys. \textbf{81}, 865 (2009).

\bibitem{Gurvits2004}
L. Gurvits, Classical complexity and quantum entanglement, J. Comput. Syst. Sci. \textbf{69}, 448 (2004).

\bibitem{Peres1996}
A. Peres, Separability Criterion for Density Matrices, Phys. Rev. Lett. \textbf{77}, 1413 (1996).

\bibitem{Terhal2000}
B. M. Terhal, Bell inequalities and the separability criterion, Phys. Lett. A \textbf{271}, 319 (2000).

\bibitem{Huang2020}
H.-Y. Huang, R. Kueng, and J. Preskill, Predicting many properties of a quantum system from very few measurements, Nat. Phys. \textbf{16}, 1050 (2020).

\bibitem{Elben2023}
A. Elben, S. T. Flammia, H.-Y. Huang, R. Kueng, J. Preskill, B. Vermersch, and P. Zoller, The randomized measurement toolbox, Nat. Rev. Phys. \textbf{5}, 9 (2023).

\bibitem{Lu2018}
S. Lu, S. Huang, K. Li, J. Li, J. Chen, D. Lu, Z. Ji, Y. Shen, D. Zhou, and B. Zeng, Separability-entanglement classifier via machine learning, Phys. Rev. A \textbf{98}, 012315 (2018).

\bibitem{Zhang2023}
L. Zhang, Z. Chen, and S.-M. Fei, Entanglement verification with deep semisupervised machine learning, Phys. Rev. A \textbf{108}, 022427 (2023).

\bibitem{Killoran2019}
N. Killoran, T. R. Bromley, J. M. Arrazola, M. Schuld, N. Quesada, and S. Lloyd, Continuous-variable quantum neural networks, Phys. Rev. Res. \textbf{1}, 033063 (2019).

\bibitem{Bangar2023}
S. Bangar, L. Sunny, K. Yeter-Aydeniz, and G. Siopsis, Experimentally realizable continuous-variable quantum neural networks, Phys. Rev. A \textbf{108}, 042414 (2023).

\bibitem{Yeganeh2026}
M. Rezaei Shokouh and H. Davoodi Yeganeh, Hybrid quantum-classical learning of nonlinear entanglement witnesses via continuous-variable quantum neural networks, J. Phys. A: Math. Theor. \textbf{59}, 415303 (2026).

\bibitem{Kalev2014}
A. Kalev and G. Gour, Mutually unbiased measurements in finite dimensions, New J. Phys. \textbf{16}, 053038 (2014).

\bibitem{Salehi2021}
M. Salehi, S. J. Akhtarshenas, M. Sarbishaei, and H. Jaghouri, Mutually unbiased measurements with arbitrary purity, Quantum Inf. Process. \textbf{20}, 401 (2021).

\bibitem{Akhtarshenas2025}
S. J. Akhtarshenas, S. Karimi, and M. Salehi, Mutually equibiased bases, Phys. Rev. A \textbf{112}, 062215 (2025).

\bibitem{Chruscinski2018}
D. Chru\'sci\'nski, G. Sarbicki, and F. Wudarski, Entanglement witnesses from mutually unbiased bases, Phys. Rev. A \textbf{97}, 032318 (2018).

\bibitem{Li2019}
T. Li, L. Lai, S.-M. Fei, and Z. Wang, Mutually unbiased measurement based entanglement witnesses, Int. J. Theor. Phys. \textbf{58}, 3973 (2019).

\bibitem{Tsybakov2009}
A. B. Tsybakov, \textit{Introduction to Nonparametric Estimation} (Springer, New York, 2009).

\bibitem{Hoeffding1963}
W. Hoeffding, Probability inequalities for sums of bounded random variables, J. Am. Stat. Assoc. \textbf{58}, 13 (1963).

\bibitem{Leshno1993}
M. Leshno, V. Y. Lin, A. Pinkus, and S. Schocken, Multilayer feedforward networks with a nonpolynomial activation function can approximate any function, Neural Netw. \textbf{6}, 861 (1993).

\bibitem{Lloyd1999}
S. Lloyd and S. L. Braunstein, Quantum Computation over Continuous Variables, Phys. Rev. Lett. \textbf{82}, 1784 (1999).

\bibitem{Bennett1999}
C. H. Bennett, D. P. DiVincenzo, T. Mor, P. W. Shor, J. A. Smolin, and B. M. Terhal, Unextendible Product Bases and Bound Entanglement, Phys. Rev. Lett. \textbf{82}, 5385 (1999).

\end{thebibliography}
\end{document}